\documentclass[aip,preprint,pop]{revtex4-2}
\usepackage{graphicx}
\usepackage{amsmath,amssymb,amsfonts,bm}
\usepackage{caption}
\usepackage[subrefformat=parens]{subcaption}
\newcommand{\dis}{\displaystyle}
\newcommand{\bv}{\boldsymbol}
\newcommand{\rme}{{\rm e}}
\newcommand{\rmi}{{\rm i}\,}
\newcommand{\muo}{\mu_{0}}
\newcommand{\td}{{\rm d}}
\newcommand{\pd}{\partial}
\newcommand{\nab}{\bv{\nabla}}
\newcommand{\dd}{\cdot\grad}
\newcommand{\grad}{\bv{\nabla}}
\newcommand{\rot}{\bv{\nabla}\times}
\newcommand{\vk}{{\bm k}}
\newcommand{\vu}{{\bm u}}
\newcommand{\vB}{{\bm B}}
\newcommand{\vJ}{{\bm J}}
\newcommand{\vx}{{\bm x}}
\newcommand{\vxi}{\bv{\xi}}
\newcommand{\betao}{\beta_{0}}
\newcommand{\vA}{v_{\rm A}}
\newcommand{\tauA}{\tau_{\rm A}}
\newcommand{\rg}{\sqrt{g}}
\newcommand{\vzero}{{\bf 0}}
\newcommand{\vrme}{{\bf e}}
\newcommand{\veps}{\varepsilon}
\newcommand{\hvn}{\hat{\bm n}}
\renewcommand{\vr}{{\bm r}}
\renewcommand{\div}{\bv{\nabla}\cdot}

\begin{document}

%\preprint{}

\title{
%RESTOK: a code for ideal and resistive MHD linear stability and response
%analyses of tokamak plasmas
Interpretation and practical resolution of numerical problem in MHD
linear response analyses of tokamak plasmas using RESTOK code
}

\author{M. Furukawa}
\email[]{furukawa@tottori-u.ac.jp}
%\thanks{}
\affiliation{
Faculty of Engineering, Tottori Univ., 
Minami 4-101, Koyama-cho, Tottori-shi, Tottori 680-8552, Japan
}

\author{N. Aiba}
%\thanks{}
\affiliation{
National Institutes for Quantum Science and Technology (QST), 
Naka, Ibaraki 311-0193, Japan
}

\date{\today}

\begin{abstract}
A numerical code RESTOK (RESponse and STability of TOKamak plasmas) has
 been developed for computing ideal and resistive magnetohydrodynamics
 (MHD) linear stability and linear response of tokamak plasmas.
The formulation and numerical methods adopted in RESTOK are described.
It is pointed out that a static magnetic perturbation causes singularity
 of the matrix to be inverted in the plasma response calculation, 
 although such static magnetic perturbations have been often applied in
 experiments.  Moreover, it is shown that the response fields oscillates
 rapidly in minor radius if the applied magnetic perturbation is taken 
 to be slightly damping for avoiding the singularity.
A toy model for the plasma response problem is introduced, and
analyzed using Laplace transform to interpret the problem;
The matrix to be inverted becomes singular not only for the static
 magnetic perturbation but also for any frequency coinciding a frequency
 in the  Alfv\'en spectra.  The practical resolution for this numerical problem
 is found to give the magnetic perturbation at the unstable side of the
 complex frequency plane where no resonance occurs for stable plasmas. 
Some examples of the response analyses based on the resolution are
presented, which show good agreement with the existing well-verified
code and the theory.
\end{abstract}


\maketitle

\section{Introduction}
\label{sec:introduction}

Plasma responses of axisymmetric tokamak plasmas 
against helical magnetic perturbations have attracted 
much attention in fusion plasma research community.  
Unintended field errors were found to 
cause locked modes\cite{Scoville-1991} that should be avoided.  
On the other hand, 
helical magnetic field perturbations have been intentionally applied to
tokamak plasmas to feedback control resistive wall
modes\cite{Ivers-1996, Okabayashi-2001, Sabbagh-2006} and 
to suppress or mitigate edge localized modes (ELMs)\cite{Evans-2004, Evans-2005,
Liang-2007, Kirk-2010, Jeon-2012, Sun-2016, Suttrop-2018, Ryan-2024}.
For understanding these experimental results, linear plasma response
calculations are essential.

There are two kinds of numerical codes for MHD linear response analyses.
One of the types, represented by MARS-F\cite{Liu-2000-MARS-F}, 
solves linearized MHD equations as a boundary-value problem to obtain a
closed loop transfer function for feedback control.  
MARS-F can be applied to resistive MHD linear response analyses of toroidally
rotating tokamak plasmas.  It also includes the parallel sound wave
damping effect\cite{Liu-2000-MARS-F}.
The other type, represented by IPEC\cite{Park-2007-IPEC} and its
generalization GPEC\cite{Park-2017-GPEC}, utilizes the solution to the
force-balance equation of the type of Newcomb
equation\cite{Newcomb-1960, Glasser-2016-DCON}. 

We have developed a numerical code, RESTOK (RESponse and STability of
TOKamak plasmas), that can analyze not only linear
response but also linear stability of tokamak plasmas on the basis of
ideal and resistive MHD.  
Note that linear stability analyses of magnetohydrodynamics (MHD) modes
are also essential for studies of magnetically confined fusion plasmas.
Various numerical codes have been developed so far for both ideal, 
resistive, or even kinetic MHD stability analyses
of tokamak plasmas
\cite{Grimm-1976-PEST,
Gruber-1981-ERATO, Bernard-1981-GATO, Grimm-1983-PEST2, Cheng-1987-NOVA,
Harley-1992-NOVA-R, Cheng-1992-NOVA-K, Bondeson-1992-MARS, 
Pletzer-1994-PEST3, Glasser-1997-DCON, Kerner-1998-CASTOR, Tokuda-1999-MARG2D,
Wilson-2002-ELITE, 
Aiba-2006-MARG2D, Zheng-2006-AEGIS, Liu-2008-MARS-K,
Aiba-2009-MINERVA, Zheng-2010-AEGIS-K, Wang-2020-RDCON}.
Some of these codes are used routinely for experimental data analyses.

In RESTOK, the governing equations are discretized as similar to the
linear stability code CASTOR\cite{Kerner-1998-CASTOR}.  
The linear response calculation is similar to
MARS-F\cite{Liu-2000-MARS-F} that solves a boundary-value problem, 
although RESTOK has not implemented the feedback calculation.
Thus the concept of the code is not very new, though,
RESTOK has several features to address.

RESTOK solves the Ohm's law for the vector potential instead of the
induction equation for the magnetic field.  
This is different from MARS-F which solves the induction equation.
The divergence-free condition of the magnetic field is automatically
satisfied in RESTOK.  
Also, since the spatial derivative
becomes one order lower, the generalization of the Ohm's law to include
such as the Hall term may be easier. 

RESTOK can flexibly change the order and the kind of finite elements 
adopted in discretizing the minor radius.  
It is known that the radial component of the
velocity field must be expressed by a finite element basis one-order higher
than the poloidal and toroidal components of the velocity field for avoiding
the spectral  
pollution\cite{Appert-1975, Rappaz-1977, Gruber-1981-ERATO}.  
Moreover, different kinds of the finite element basis such as Hermite
and Lagrange elements are implemented in RESTOK.  The third-order
Hermite elements are continuous in its value and also the derivative
across the grid points.
On the other hand, the third-order Lagrange elements, though its order
is the same as the Hermite elements, can express continuous functions
but their radial derivatives are not necessarily continuous. 
If the plasma is at the marginal stability against ideal MHD
modes, the radial mode structure becomes singular at the resonant
surfaces.  This behavior may be better approximated by the Lagrange
elements.  However, the radial mode 
structure of the resistive MHD modes have continuous radial
derivative at the resonant surfaces.  This kind of mode structure may be
better expressed by using finite elements such as the third-order
Hermite elements. 

In solving the boundary-value problem for the plasma response
calculations, a numerical problem arises because of the 
Alfv\'en resonance.
For example, if we try to solve the boundary-value problem for obtaining
a plasma response to a static magnetic perturbation, 
the discretized matrix of the force operator cannot be inverted because
the rational surface becomes singular.  
A little more details will be explained in the main body of the present
paper.  
To interpret and to resolve the problem, a toy model
for the plasma response problem is introduced.  By considering the
Laplace transform analysis of the toy model, we explain the origin of
the numerical problem and propose how to resolve it practically.

The remainder of the paper is organized as follows.
Section~\ref{sec:RESTOK} describes the development of the RESTOK code. 
%In Sec.~\ref{subsec:governingEquation}, the governing equations and their
%normalization are explained.  RESTOK solves the weak form of the
%governing equations, which is explained in Sec.~\ref{subsec:weakForm}.
%The weak form is discretized in Sec.~\ref{subsec:discretization}.
%Section~\ref{subsec:numericalScheme} explains the numerical schemes adopted
%in RESTOK.
In Sec.~\ref{sec:numericalProblem},
the numerical problem that arises in the response calculations
are explained.  
Then Sec.~\ref{sec:toyModelAnalysis} is devoted to the toy model
analysis to interpret and to resolve the problem.
Based on the practical resolution, 
%Sec.~\ref{sec:linearResponse} presents numerical results of linear plasma
%response analyses.  
%After explaining some notes on the response analyses in 
%Sec.~\ref{subsec:noteResponseCalculation}
Sec.~\ref{subsec:idealLinearResponse} and 
Sec.~\ref{subsec:resistiveLinearResponse} present 
results of ideal and resistive MHD linear response analyses, respectively.
Good agreement with the existing code or theory are confirmed in 
%Sec.~\ref{sec:linearStability} and 
Sec.~\ref{sec:linearResponse}.
Conclusions are given in Sec.~\ref{sec:conclusion}.
Appendix~\ref{sec:toyModelAdditional} 
provides additional material regarding the toy model.
Also, examples of the ideal and resistive MHD linear stability analyses are
presented in Appendix~\ref{sec:linearStability} for a reference.

\section{RESTOK code}
\label{sec:RESTOK}

\subsection{Governing equation}
\label{subsec:governingEquation}

Let us consider an axisymmetric tokamak plasma which is surrounded by a
vacuum. 
In the vacuum region, there exists a perfectly conducting wall for the
stability calculations, or a surface on which perturbed magnetic field
is given for the response calculations.

In the plasma region, linearized MHD equations
\begin{align}
 -\rmi \omega \rho \tilde{\vu}
&=
 - \rho ( \vu \dd \tilde{\vu} + \tilde{\vu} \dd \vu )
 - \tilde{\rho} \vu \dd \vu
%\nonumber 
%\\
%& \quad
% + \vJ \times ( \rot \tilde{\bv{A}} )
% + \left\{ \rot ( \rot \tilde{\bv{A}} ) \right\} \times \vB
 + \vJ \times \tilde{\vB}
 + \tilde{\vJ} \times \vB
- \frac{1}{2} \nab \tilde{P},
\label{eq:linEqMotion}
\\
 -\rmi \omega \tilde{\bv{A}}
&=
 \tilde{\vu} \times \vB
+ \vu \times \tilde{\vB}
-\frac{\eta}{S} \tilde{\vJ},
\label{eq:linOhmLaw}
\\
 -\rmi \omega \tilde{P}
&=
 -\vu \dd \tilde{P}
 -\tilde{\vu} \dd P
 -\varGamma \tilde{P} \div \vu
 -\varGamma P \div \tilde{\vu}
\label{eq:linAdiabaticEq}
\\
 -\rmi \omega \tilde{\rho}
&=
 -\vu \dd \tilde{\rho}
 -\tilde{\vu} \dd \rho
 - \tilde{\rho} \div \vu
 - \rho \div \tilde{\vu},
\label{eq:linContinuityEq}
\end{align}
are solved, 
where each physical quantity $Q(\vr, t)$ is linearized as 
$Q = Q_{0} (\vr) + \tilde{Q}(\vr) \rme^{-\rmi \omega t}$
and the subscript 0 denoting the equilibrium is omitted.
The position vector is denoted by $\vr$.
Here, $\rho$, $\vu$, $\bv{A}$, $\vB$, $\vJ$ and $P$ are
mass density, flow velocity, vector potential, 
magnetic field, current density,
and pressure, respectively.
Note that an equilibrium flow velocity $\vu$ is retained.

Variables in Eqs.~(\ref{eq:linEqMotion})--(\ref{eq:linContinuityEq}) are
normalized by using their typical values  
$\rho_{0}$, $u_{0}$, $A_{0}$, $B_{0}$, $J_{0}$ and $p_{0}$.
The typical velocity $u_{0}$ is taken to be 
a typical Alfv\'en velocity
$V_{\mathrm{A}} := B_{0} / \sqrt{\muo \rho_{0}}$, 
where $\muo$ is the vacuum permeability.  
Introducing a typical length $L_{0}$, 
a typical time $t_{0} := L_{0} / u_{0}$ is defined.
Also, $B_{0} = A_{0} / L_{0}$ and 
$\muo J_{0} = B_{0} / L_{0}$ are used.
Then, the normalized magnetic field $\vB = \rot \bv{A}$ and 
the current density $\vJ = \rot \vB$, respectively.
The typical beta value is defined by $\betao := 2 \muo p_{0} / B_{0}^{2}$, 
and the capital $P$ expresses the normalized pressure multiplied by $\betao$.
The reason for the factor $1/2$ in front of $\grad \tilde{P}$ 
in Eq.~(\ref{eq:linEqMotion}) is due to this normalization.
%Variables without the tildes denote equilibrium quantities.
The adiabatic index is written as $\varGamma$,
and the normalized plasma resistivity is given by 
$\eta(\vr) / S$ where $S$ is the Lundquist number which is defined as
$S := \muo V_{\mathrm{A}} L_{0} / \eta_{0}$ 
with $\eta_{0}$ being a typical resistivity. 

The governing equations as well as the formulation explained below 
are similar to the ones adopted in the CASTOR 
code\cite{Kerner-1998-CASTOR}, although 
Eqs.~(\ref{eq:linEqMotion})--(\ref{eq:linContinuityEq})
include only resistivity term in the Ohm's law (\ref{eq:linOhmLaw})
as a dissipation.
%Note that the Ohm's law  is adopted instead of the
%induction equation as in usual MHD.  
The gauge for the electromagnetic field is chosen so that the
scalar potential becomes zero also as
Ref.~\onlinecite{Kerner-1998-CASTOR}.

In the vacuum region, we solve 
the divergence-free condition of the magnetic field
and the Amp\`ere's law 
\begin{align}
 \div \tilde{\vB}_{\mathrm{v}} 
&=
 0,
\label{eq:linMagGaussVac}
\\
 \rot \tilde{\vB}_{\mathrm{v}}
&=
 \vzero,
\label{eq:linAmpereLawVac}
\end{align}
where the magnetic field in the vacuum region is also linearized as 
$\vB_{\mathrm{v}}(\vr, t) = \vB_{\mathrm{v}0}(\vr) 
+ \tilde{\vB}_{\mathrm{v}}(\vr) \rme^{-\rmi \omega t}$.
By expressing the perturbed magnetic field in the vacuum region as
\begin{equation}
 \tilde{\vB}_{\rm v} = \nab \tilde{\chi}
\label{eq:linMagPotential}
\end{equation}
where $\tilde{\chi}(\vr)$ is the magnetic scalar potential, 
Eq.~(\ref{eq:linAmpereLawVac}) is trivially satisfied.
By substituting Eq.~(\ref{eq:linMagPotential}) into 
Eq.~(\ref{eq:linMagGaussVac}), we obtain the Laplace equation
\begin{equation}
 \div \nab \tilde{\chi} = 0.
\label{eq:vacuumEq}
\end{equation}
Equation~(\ref{eq:vacuumEq}) is solved in the vacuum region.

The boundary conditions at the plasma--vacuum interface 
$S_{\mathrm{p}}$ 
are linearized around the unperturbed interface to yield
\begin{align}
&
 0 
=
 -\hvn \cdot \rot ( \tilde{\vxi} \times \vB ) + \hvn \cdot \tilde{\vB},
\label{eq:linBDCPVnormalB}
\\
&
 0 
=
 -\hvn \cdot \rot ( \tilde{\vxi} \times \vB_{\rm v} ) + \hvn \cdot \tilde{\vB}_{\rm v},
\label{eq:linBDCPVnormalBv}
\\
&
 -\frac{\varGamma P}{2} \div \tilde{\vxi}
+ \vB \cdot \tilde{\vB}
+ \tilde{\vxi} \dd \left( \frac{B^{2}}{2} \right)
=
 \vB_{\rm v} \cdot \tilde{\vB}_{\rm v}
+\tilde{\vxi} \dd \left( \frac{B_{\rm v}^{2}}{2} \right),
\label{eq:linBDCPVtotalPressure}
\end{align}
where $\hvn$ is the unit normal of the unperturbed interface, 
$\vB$ and $\vB_{\mathrm{v}}$ are the equilibrium magnetic fields at the
plasma side and the vacuum side, respectively,
and $B$ and $B_{\mathrm{v}}$ are their magnitudes, respectively.
The plasma displacement $\tilde{\vxi}$ is expressed as
$\vxi(\vx, t) = \tilde{\vxi}(\vx) \rme^{-\rmi \omega t}$.
%The boundary condition (\ref{eq:linBDCPVnormalB}) is trivially satisfied
%in the plasma region since 
%$\tilde{\vB} = \rot ( \tilde{\vxi} \times \vB)$.

For the stability calculations, a perfectly conducting wall is assumed
in the vacuum region.  On the wall surface $S_{\mathrm{w}}$, 
\begin{equation}
 \tilde{\vB}_{\mathrm{v}} \cdot \hvn = 0
\label{eq:linBDCiWnormalBv}
\end{equation}
is imposed, where $\hvn$ is the unit normal vector of the wall surface.

For the response calculations, a normal component of 
a perturbed magnetic field is given as
\begin{equation}
 \tilde{\vB}_{\mathrm{v}} \cdot \hvn \neq 0
\label{eq:linBDCcSnormalBv}
\end{equation}
on a surface in the vacuum region, which is called a coil surface 
$S_{\mathrm{c}}$ in the following.

\subsection{Weak form}
\label{subsec:weakForm}

The code utilizes the weak form.
The boundary conditions described in Sec.~\ref{subsec:governingEquation}
will be implemented as natural boundary conditions.

Multiplying Eq.~(\ref{eq:linEqMotion}) by a test function $\bar{\vu}$ that
satisfies the same boundary condition as $\tilde{\vu}$ and integrating
it in a plasma region $V_{\rm p}$ yields
\begin{align}
  -\rmi \omega 
\int_{V_{\rm p}} \td V \,
\rho \bar{\vu} \cdot \tilde{\vu}
&=
\int_{V_{\rm p}} \td V \,
 \left\{
\bar{\vu} \cdot
 \left(
 - \rho \vu \dd \tilde{\vu} - \rho \tilde{\vu} \dd \vu 
 - \tilde{\rho} \vu \dd \vu
 + \vJ \times \tilde{\vB}
 \right)
 \right.
\nonumber 
\\
& \hspace*{2cm}
 \left.
 + \tilde{\vB} \cdot \rot ( \vB \times \bar{\vu} ) 
 + \frac{1}{2} \tilde{P} \div \bar{\vu}
 \right\}
\nonumber
\\
&
\quad
-\int_{S_{\rm p}} \td S \,
( \hvn \cdot \bar{\vu} )
\vB \cdot \tilde{\vB}_{\rm v}
\label{eq:linEqMotionWeakForm}
\end{align}
where $\td V$ and $\td S$ are volume and surface elements, respectively.
The terms $\bar{\vu} \cdot \tilde{\vJ} \times \vB$ and 
$\bar{\vu} \cdot \grad \tilde{P}$ are integrated by parts,
and the relation\cite{F-R-1960} between $\tilde{P}$ and $\tilde{\vxi}$
\begin{equation}
 \tilde{P}
=
 -\tilde{\vxi} \dd P
 -\varGamma P \div \tilde{\vxi}
\label{eq:linP-xi}
\end{equation}
is used to express
\begin{equation}
 \vB \cdot \tilde{\vB}
+ \frac{1}{2} \tilde{P}
=
\vB_{\rm v} \cdot \tilde{\vB}_{\rm v}
+ \frac{1}{2} ( \tilde{\vxi} \cdot \hvn )
 \hvn \cdot [\![ \nab \left( B^{2} + P \right) ]\!],
\end{equation}
where the jump of a quantity $Q$ on $S_{\mathrm{P}}$ is expressed by
$[\![ Q ]\!] := Q_{\rm v} - Q$.
It is assumed that there is no equilibrium surface current on $S_{\mathrm{P}}$
so that the jump term drops.
Also, $\vB_{\mathrm{v}} = \vB$ if there is no surface current on 
$S_{\mathrm{P}}$, and it is substituted 
in the last term of Eq.~(\ref{eq:linEqMotionWeakForm}).

Similarly, the weak form of the Ohm' law (\ref{eq:linOhmLaw}) is
obtained by multiplying a test function $\bar{\bv{A}}$ and 
integrating in $V_{\rm p}$ as
\begin{align}
  -\rmi \omega 
\int_{V_{\rm p}} \td V \,
\bar{\bv{A}} \cdot
\tilde{\bv{A}}
&=
\int_{V_{\rm p}} \td V \,
\bar{\bv{A}} \cdot
\left(
 \tilde{\vu} \times \vB
+ \vu \times \tilde{\vB}
\right)
\nonumber
\\
& \quad \quad
- \frac{1}{S} \int_{V_{\rm p}} \td V \,
 \tilde{\vB} \cdot \rot ( \eta \bar{\bv{A}} )
+ \frac{1}{S} 
\int_{S_{\rm p}} \td S \,
\eta \, \hvn \cdot \bar{\bv{A}} \times \tilde{\vB}_{\rm v},
\label{eq:linOhmLawWeakForm}
\end{align}
where $\bar{\bv{A}} \cdot \eta \tilde{\vJ}$ is integrated by parts
and $\tilde{\vB} = \tilde{\vB}_{\mathrm{v}}$ is used for resistive
plasmas.  Note that this term only appears for resistive plasmas 
with $\eta / S \neq 0$.

The weak form of the adiabatic equation (\ref{eq:linAdiabaticEq})
is obtained by simply multiplying a test function $\bar{P}$ and integrating over 
$V_{\mathrm{p}}$ as 
\begin{equation}
 -\rmi \omega \int_{V_{\rm p}} \td V \,
 \bar{P} \tilde{P}
=
 \int_{V_{\rm p}} \td V \,
 \bar{P} 
 (
 -\vu \dd \tilde{P}
 -\tilde{\vu} \dd P
 -\varGamma \tilde{P} \div \vu
 -\varGamma P \div \tilde{\vu}
 ).
\label{eq:linAdiabaticEqWeakForm}
\end{equation}

Lastly, the weak form of the continuity equation (\ref{eq:linContinuityEq})
is similarly obtained as that of the adiabatic equation
(\ref{eq:linAdiabaticEq}) by multiplying a test function $\bar{\rho}$
and integrating over $V_{\mathrm{p}}$ as 
\begin{equation}
  -\rmi \omega \int_{V_{\rm p}} \td V \,
 \bar{\rho} \tilde{\rho}
=
 \int_{V_{\rm p}} \td V \,
 \bar{\rho} 
 (
 -\vu \dd \tilde{\rho}
 -\tilde{\vu} \dd \rho
 - \tilde{\rho} \div \vu
 - \rho \div \tilde{\vu}
 ).
\label{eq:linContinuityEqWeakForm}
\end{equation}

In the vacuum region, the weak form is obtained by 
multiplying Eq.~(\ref{eq:vacuumEq}) by a test function $\bar{\chi}$
satisfying the same boundary condition as $\tilde{\chi}$, and 
integrating in the vacuum region $V_{\mathrm{v}}$ to yield
\begin{equation}
 \int_{V_{\rm v}} \td V \,
 ( \nab \bar{\chi} ) \cdot ( \nab \tilde{\chi} )
 = 
 -\int_{S_{\rm p}} \td S \,
 \bar{\chi} \hvn \cdot \tilde{\vB}
+
 \int_{S_{\rm c}} \td S \,
 \bar{\chi} \hvn \cdot \nab \tilde{\chi},
\label{eq:vacuumEqweak}
\end{equation}
where integration by parts is performed, 
and the boundary condition 
$\hvn \cdot \tilde{\vB}_{\mathrm{v}} = \hvn \cdot \tilde{\vB}$
on $S_{\mathrm{p}}$ is substituted.
The unit normal vector $\hvn$ is taken to be outward in the minor radius
direction. 
For the stability analyses where the perfectly conducting wall is
assumed, the surface term arising from the integration by parts 
on $S_{\mathrm{w}}$ vanishes
due to the boundary condition Eq.~(\ref{eq:linBDCiWnormalBv}).
The second term on the right-hand side 
arises for the response analyses only. 

It is convenient to divide $\tilde{\chi}$ as
\begin{equation}
 \tilde{\chi} = \tilde{\chi}_{\mathrm{iw}} + \tilde{\chi}_{\mathrm{mp}},
\end{equation}
where $\tilde{\chi}_{\mathrm{iw}}$ corresponds to a solution satisfying
the boundary condition for the perfectly conducting wall,
while $\tilde{\chi}_{\mathrm{mp}}$ corresponds to a solution 
with a given magnetic perturbation.
Explicitly, 
$\tilde{\chi}_{\mathrm{iw}}$ satisfies 
\begin{equation}
 \int_{V_{\rm v}} \td V \,
 ( \nab \bar{\chi}_{\mathrm{iw}} ) \cdot ( \nab \tilde{\chi}_{\mathrm{iw}} )
 = 
 -\int_{S_{\rm p}} \td S \,
 \bar{\chi}_{\mathrm{iw}} \hvn \cdot \tilde{\vB}.
\label{eq:vacuumEqIWweak}
\end{equation}
On the other hand, 
$\tilde{\chi}_{\mathrm{mp}}$ is chosen to satisfy 
\begin{equation}
 \int_{V_{\rm v}} \td V \,
 ( \nab \bar{\chi}_{\mathrm{mp}} ) \cdot ( \nab \tilde{\chi}_{\mathrm{mp}} )
 = 
 \int_{S_{\rm c}} \td S \,
 \bar{\chi}_{\mathrm{mp}} \hvn \cdot \nab \tilde{\chi}_{\mathrm{mp}},
\label{eq:vacuumEqMPweak}
\end{equation}
where the boundary condition 
$\hvn \cdot \grad \tilde{\chi}_{\mathrm{mp}} = 0$
is imposed on $S_{\mathrm{p}}$ so that the first term on the 
right-hand side of Eq.~(\ref{eq:vacuumEqweak}) vanishes.

\subsection{Discretization}
\label{subsec:discretization}

Let us introduce a flux coordinate system 
$(s, \theta, \zeta)$ in the plasma region,
where $s$ is a flux label, $\theta$ is a poloidal angle,
and $\zeta$ is a toroidal angle.
The flux label $s$ is normalized such that $s = 0$ at the magnetic axis
and $s = 1$ at the plasma edge.
The toroidal angle $\zeta$ is chosen to be a geometric angle but 
$\zeta = - \phi$, where $\phi$ is the azimuth of the conventional
right-handed cylindrical coordinates $(R, \phi, Z)$.
The poloidal angle $\theta$ is taken as a straight-field-line
coordinate; the magnetic field lines look straight on the
$\theta$--$\zeta$ plane. 

Using this coordinate system,
vector quantities are expressed as
\begin{align}
 \tilde{\vu}
&=
 \frac{R^{2}}{\rg}
 \left(
   \tilde{u}^{1} \vrme_{s} 
  +\tilde{u}^{2} \vrme_{\theta} 
  +\tilde{u}^{3} \vrme_{\zeta} 
 \right),
\\
 \tilde{\bv{A}}
&=
 \tilde{A}_{1} \nab s
+\tilde{A}_{2} \nab \theta
+\tilde{A}_{3} \nab \zeta,
\end{align}
where $\sqrt{g}$ is the Jacobian of the $(s, \theta, \zeta)$ coordinate system, 
$\vrme_{s} := \pd \vr / \pd s$, 
$\vrme_{\theta} := \pd \vr / \pd \theta$, 
$\vrme_{\zeta} := \pd \vr / \pd \zeta$, 
and $R$ is the distance from the symmetry axis.
The counter part variables $\bar{\vu}$ and $\bar{\bv{A}}$ are also
expressed in these forms.

The coordinate system $(s, \theta, \zeta)$ in the
plasma region is extended to the vacuum region
as $( s_{\mathrm{v}}, \theta_{\mathrm{v}}, \zeta_{\mathrm{v}} )$.
The toroidal angle is simply taken as $\zeta_{\mathrm{v}} = \zeta$.
In the present version of the code,
a straight line is drawn on a constant $\zeta$ surface 
from the magnetic axis to a point on the
plasma--vacuum interface where $s=1$ and $\theta$ being some value, say
$\theta_{0}$,  
and the line is extended to the vacuum region.
On this line, the poloidal angle $\theta_{\mathrm{v}}$ is taken to be
the same value $\theta_{0}$.  The radial coordinate $s_{\mathrm{v}}$
increases on the line segment from $s_{\mathrm{v}} = 1$ on the
plasma--vacuum interface to $2$ on the perfectly conducting wall or on
the coil surface.  Note that those values of $s_{\mathrm{v}}$ themselves
are not important though.

The perturbed quantities in the plasma region are discretized by using 
finite elements in the $s$ direction and Fourier expansions in $\theta$
and $\zeta$ directions as 
\begin{align}
 \tilde{Q}(s, \theta, \zeta)
&=
 \sum_{m}
 \tilde{Q}_{m,n} (s) \, \rme^{\rmi m \theta} \rme^{\rmi n \zeta}
\\
&=
 \sum_{j, m}
 \tilde{Q}_{j,m,n} \, e^{\tilde{Q}}_{j}(s) \, \rme^{\rmi m \theta} \rme^{\rmi n \zeta},
\end{align}
where $\tilde{Q}$ represents each of $\tilde{u}^{1}$, $\tilde{u}^{2}$,
$\tilde{u}^{3}$, $\tilde{A}_{1}$, $\tilde{A}_{2}$, $\tilde{A}_{3}$,
$\tilde{\rho}$, $\tilde{P}$ and their counter parts,
where $e^{\tilde{Q}}_{j}(s)$ denotes the $j$-th finite element basis 
for the variable $\tilde{Q}$.
The poloidal and the toroidal mode numbers are denoted by 
$m$ and $n$, respectively.

The range of the plasma minor radius $0 \leq s \leq 1$ is divided into 
$N_{s}$ intervals, and the grid points are denoted by 
$s_{i}$ with $i = 0, \ldots, N_{s}$.
The $i$-th interval is the region $s_{i-1} \leq s \leq s_{i}$.
The grid points are chosen so that every rational surface in the
plasma coincides with a grid point.  The grid points can be
accumulated around the rational surface.
The integration in the radial direction appearing in the weak forms is
performed by the Gauss--Legendre quadrature.

The third- and second-order Lagrange elements, the third-order Hermite
element, and the tent and piece-wise constant elements are implemented.
Note that the number of the finite element basis in each interval 
depends on the order of the scheme.  For example, the third-order
elements have four basis in each interval.
The finite element basis for $\tilde{u}^{1}$,
$\tilde{A}_{2}$ and $\tilde{A}_{3}$ are taken to be 
one-order higher than the others to avoid spectral 
pollution\cite{Appert-1975, Rappaz-1977, Gruber-1981-ERATO}.

In the vacuum region, $\tilde{\chi}$ and the counterpart are discretized 
similarly in the 
$( s_{\mathrm{v}}, \theta_{\mathrm{v}}, \zeta_{\mathrm{v}} )$  
coordinates.  The grid points in $s_{\mathrm{v}}$ is chosen so that each
interval has the same distance in physical space.
Note that the shape of the perfectly conducting wall or the coil surface 
is taken to be the same as the plasma--vacuum interface in the present
version of the code.

The perturbed quantities are assumed to behave regularly at the
magnetic axis.  Explicitly,
$\tilde{u}^{1}_{m,n}(0) = \tilde{u}^{3}_{m,n}(0) = \tilde{A}_{2, m, n}(0)$ 
for all $m$, 
$\td \tilde{u}^{2}_{m,n}(0) / \td s  
= \td \tilde{A}_{1, m, n}(0) / \td s = 0$ for $|m| = 1$ 
and 
$\tilde{u}^{2}_{m,n}(0) = \tilde{A}_{1, m, n}(0) = 0$ for $|m| \neq 1$,
$\td \tilde{A}_{3, m, n}(0) / \td s 
= \td \tilde{p}_{m, n}(0) / \td s 
= \td \tilde{\rho}_{m, n}(0) / \td s = 0$ for $m = 0$
and 
$\tilde{A}_{3, m, n}(0)
= \tilde{p}_{m, n}(0)
= \tilde{\rho}_{m, n}(0) = 0$ for $m \neq 0$.
These are implemented as natural boundary conditions or by 
removing unnecessary finite element basis that can express irregular
behavior in the radial interval containing the magnetic axis, or in the
1st interval.

\subsection{Numerical scheme}
\label{subsec:numericalScheme}

For stability analyses under a fixed boundary condition, 
the discretized versions of Eqs.~(\ref{eq:linEqMotionWeakForm}),
(\ref{eq:linOhmLawWeakForm}), (\ref{eq:linAdiabaticEqWeakForm}),
(\ref{eq:linContinuityEqWeakForm}) 
are solved by simply imposing
\begin{align}
 \tilde{u}^{1}_{m,n}(1)
&=
 0,
\\
 \tilde{A}_{2, m,n}(1)
&=
 0,
\\
 \tilde{A}_{3, m,n}(1)
&=
 0
\end{align}
on the plasma--vacuum interface $S_{\mathrm{p}}$ 
so that 
$\tilde{\vu} \cdot \grad s = \tilde{\vB} \cdot \grad s = 0$
on $S_{\mathrm{p}}$.

For stability analyses under a free boundary condition,
the discretized versions of Eqs.~(\ref{eq:linEqMotionWeakForm}),
(\ref{eq:linOhmLawWeakForm}), (\ref{eq:linAdiabaticEqWeakForm}),
(\ref{eq:linContinuityEqWeakForm}) 
and (\ref{eq:vacuumEqIWweak}) 
are solved numerically
as an eigenvalue problem for stability analyses.
For response analyses, Eq.~(\ref{eq:vacuumEqMPweak}) in addition 
are solved as a boundary-value problem.
In both cases, the equations in the vacuum region 
can be solved separately from equations in the plasma
region in advance as explained below.

The boundary terms in 
Eqs.~(\ref{eq:linEqMotionWeakForm}) and 
(\ref{eq:linOhmLawWeakForm}) both include 
$\tilde{\chi}_{m,n}$
%$ =
%\tilde{\chi}_{\mathrm{iw},m,n}
%+ \tilde{\chi}_{\mathrm{mp},m,n}$ 
on $S_{\mathrm{p}}$.  Therefore, it must be expressed in terms of
quantities in the 
plasma region to solve Eqs.~(\ref{eq:linEqMotionWeakForm}),
(\ref{eq:linOhmLawWeakForm}), (\ref{eq:linAdiabaticEqWeakForm}) and
(\ref{eq:linContinuityEqWeakForm}) separately from 
Eq.~(\ref{eq:vacuumEqweak}).

On the other hand, the boundary term 
on $S_{\mathrm{p}}$ in
Eq.~(\ref{eq:vacuumEqIWweak}) includes $\tilde{A}_{2,m,n}$
and $\tilde{A}_{3,m,n}$.  Specifically,
\begin{equation}
 \int_{S_{\rm p}} \td S \,
 \bar{\chi}_{\mathrm{iw}} \hvn \cdot \tilde{\vB}
=
(2 \pi)^{2}
\sum_{m} \bar{\chi}_{\mathrm{iw},-m,-n}
( 
  \rmi m \tilde{A}_{3,m,n}
 -\rmi n \tilde{A}_{2,m,n}
).
\end{equation}
Thus we solve Eq.~(\ref{eq:vacuumEqIWweak})
under boundary conditions 
\begin{align}
&
 \int_{S_{\rm p}} \td S \,
 \bar{\chi}_{\mathrm{iw}} \hvn \cdot \nab \tilde{\chi}_{\mathrm{iw}}
 = 
(2 \pi)^{2}
\sum_{m} \bar{\chi}_{\mathrm{iw},-m,-n}
 \delta_{m\ell},
\\
&
 \int_{S_{\rm w}} \td S \,
 \bar{\chi}_{\mathrm{iw}} \hvn \cdot \nab \tilde{\chi}_{\mathrm{iw}}
 = 0
\end{align}
where $\ell$ is an integer in the same range as the poloidal mode numbers, 
and let us write the solution for each $\ell$ as
\begin{equation}
 G_{\ell}(s_{\rm v}, \theta_{\rm v}, \zeta_{\rm v})
=
 \rme^{\rmi n \zeta_{\rm v}}
 \sum_{m} G_{\ell m}(s_{\rm v}) \rme^{\rmi m \theta_{\rm v}}.
\end{equation}
This $G_{\ell}$ is some sort of Green's function in the vacuum region
for a given perturbation on $S_{\mathrm{p}}$ 
which is of the Kronecker's delta type in the poloidal mode number.

Then,
\begin{align}
 \tilde{\chi}_{\mathrm{iw}}
&=
 \sum_{\ell}  
 ( \rmi \ell \tilde{A}_{3,\ell,n}
  -\rmi n \tilde{A}_{2,\ell,n} )
 G_{\ell}
\nonumber
\\
%&=
&=
 \rme^{\rmi n \zeta_{\rm v}}
 \sum_{m}
 \left\{
 \sum_{\ell}  
 ( \rmi \ell \tilde{A}_{3,\ell,n}
  -\rmi n \tilde{A}_{2,\ell,n} )
  G_{\ell m}
 \right\}
  \rme^{\rmi m \theta_{\rm v}}.
\label{eq:tchiIW}
\end{align}
This relation is used to express $\tilde{\chi}_{\mathrm{iw},m,n}$,
a part of $\tilde{\chi}_{m,n}$, 
by $\tilde{A}_{2}$ and $\tilde{A}_{3}$
appearing in the boundary terms of Eqs.~(\ref{eq:linEqMotionWeakForm})
and (\ref{eq:linOhmLawWeakForm}).
Therefore, the equation in the vacuum can be separately solved before
the equations in the plasma are solved in the stability analyses.
Note that the stability analyses 
under the perfectly conducting wall condition
do not require $\tilde{\chi}_{\mathrm{mp}}$.

For response analyses,
Eq.~(\ref{eq:vacuumEqMPweak}) is solved for a given 
$\hvn \cdot \grad \tilde{\chi}_{\mathrm{mp}}$ on $S_{\mathrm{c}}$,
while $\hvn \cdot \grad \tilde{\chi}_{\mathrm{mp}} = 0$ on $S_{\mathrm{p}}$
as a natural boundary condition. 
Although $\hvn \cdot \grad \tilde{\chi}_{\mathrm{mp}} = 0$, 
$\tilde{\chi}_{\mathrm{mp}}$ itself can be non-zero on
$S_{\mathrm{p}}$.  
Thus the vacuum solution $\tilde{\chi}_{\mathrm{mp}}$ corresponding to
the applied magnetic field perturbation is included through
Eqs.~(\ref{eq:linEqMotionWeakForm})
and (\ref{eq:linOhmLawWeakForm}) 
as the source terms.
The other vacuum solution $\tilde{\chi}_{\mathrm{iw}}$ satisfying the
perfectly conducting wall condition is included through Eq.~(\ref{eq:tchiIW}).

Now, the stability analyses are performed by solving an eigenvalue problem
of the form
\begin{equation}
-\rmi \omega \mathsf{B} v = \mathsf{A} v,
\label{eq:discreteEqStability}
\end{equation}
where $\omega$ is the eigenvalue and $v$ is the corresponding 
eigenvector,
$\mathsf{B}$ and $\mathsf{A}$ are matrices 
obtained by discretizing the weak forms
(\ref{eq:linEqMotionWeakForm}),
(\ref{eq:linOhmLawWeakForm}), (\ref{eq:linAdiabaticEqWeakForm}) and
(\ref{eq:linContinuityEqWeakForm}).
Equation~(\ref{eq:discreteEqStability}) is solved
numerically by the inverse iteration method with eigenvalue shift 
 or ARPACK\cite{ARPACK}
in the present version of the code.

On the other hand, the response analyses are performed by solving 
\begin{equation}
( -\rmi \omega_{\mathrm{mp}} \mathsf{B} - \mathsf{A} ) v = y,
\label{eq:discreteEqResponse}
\end{equation}
where $\omega_{\mathrm{mp}}$ denotes the angular frequency of the given
magnetic perturbation, $v$ expresses the response field, 
and $y$ corresponds to the vector corresponding to the 
boundary terms in Eqs.~(\ref{eq:linEqMotionWeakForm})
and (\ref{eq:linOhmLawWeakForm}) originating from the 
magnetic perturbation on $S_{\mathrm{c}}$.  
Equation~(\ref{eq:discreteEqResponse}) is solved by 
LAPACK\cite{LAPACK}.
%The relation between the solution to Eq.~(\ref{eq:discreteEqResponse})
%and that by the Laplace transform analysis is discussed
%in Sec.~\ref{sec:toyModelAnalysis} using a toy model.

\section{Numerical problem in response analysis}
\label{sec:numericalProblem}

%In the response analysis, we solve 
%Eq.~(\ref{eq:discreteEqResponse}) as a boundary-value problem.
Let us consider a case where a static magnetic perturbation is
applied to a static and zero-beta tokamak equilibrium.
The static magnetic perturbation is often applied in experiments.  We
set $\omega_{\mathrm{mp}} = 0$ for this case.
The static and zero-beta equilibrium is often used for benchmark tests
of a code since the situation may be easier for comparing with
theoretical results.  Then we set $\vu = \vzero$ and $P = 0$.

It is easy to see that the matrix inversion in solving 
Eq.~(\ref{eq:discreteEqResponse}) fails in this situation.
The left-hand side of the adiabatic 
equation~(\ref{eq:linAdiabaticEqWeakForm}) vanishes since
$\omega_{\mathrm{mp}} = 0$.
The right-hand side of Eq.~(\ref{eq:linAdiabaticEqWeakForm}) 
also vanishes since $\vu = \vzero$ and $P = 0$.
Then the rows in the matrix 
$( -\rmi \omega_{\mathrm{mp}} \mathsf{B} - \mathsf{A} )$ 
corresponding to the adiabatic equation 
become zero,
% in Eq.~(\ref{eq:discreteEqResponse}), 
and the matrix cannot be inverted.
This is a very simple case where the matrix inversion fails.

The inverse of $( -\rmi \omega_{\mathrm{mp}} \mathsf{B} - \mathsf{A} )$ 
can exist if a non-zero $\omega_{\mathrm{mp}}$ is appropriately chosen 
even for the static and zero-beta
equilibria.  To consider what is the appropriate $\omega_{\mathrm{mp}}$, 
let us observe numerically what happens when
 $\omega_{\mathrm{mp}} \neq 0$ is set in RESTOK for 
the static and zero-beta equilibrium.
We used a large-aspect-ratio and a circular-cross-section tokamak
equilibrium.   The aspect ratio was $A=10$.
The safety factor $q$ profile 
was chosen to be $q(r) = q_{0} / ( 1 - r^{2} / (2 a^{2}) )$,
where $r$ is the minor radius, and $q_{0}$ is the safety factor on the
magnetic axis $r = 0$. 
We took $q_{0} = 1.1$, then the safety factor at the plasma edge 
$r = a$ is $q_{a} = 2.2$.  Thus $q=2$ surface exists in the plasma.

The magnetic perturbation with the poloidal mode number $m=2$
and the toroidal mode number $n = 1$ was given at 
$r = r_{\mathrm{c}} = 1.2 a$, 
and its amplitude was 
$( \tilde{\vB}_{\mathrm{v}}\cdot\hvn )_{(m,n)=(2,1)} = 10^{-3} B_{0}$
where $B_{0}$ is the magnitude of the magnetic field at the magnetic axis.
The Lundquist number was $S=10^{6}$, and the resistivity was taken to be
uniform within the plasma.

\begin{figure}[h]
  \begin{minipage}[t]{0.45\textwidth}
    \centering
    \includegraphics[width=\textwidth]{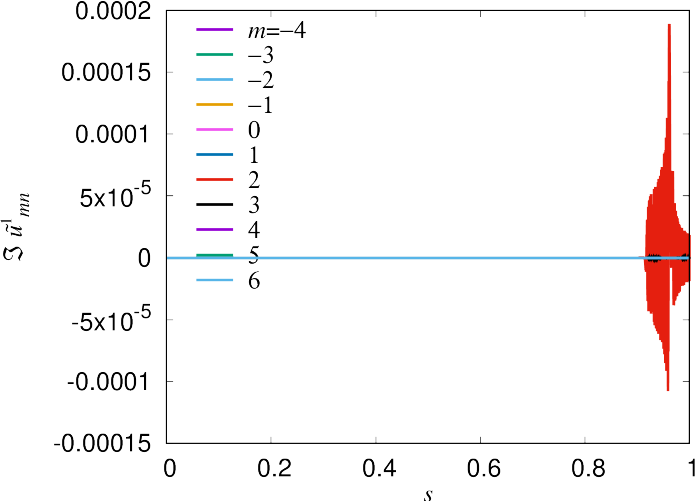}
%    \subcaption{$\omega_{\mathrm{mp}} / \omega_{\mathrm{A}} = - 10^{-6} \rmi$.}
    \subcaption{$\omega_{\mathrm{mp}} \tau_{\mathrm{A}} = - 10^{-6} \rmi$.}
    \label{subfig:s-up1i-omgmpm1m6}
  \end{minipage}
  \begin{minipage}[t]{0.45\textwidth}
    \centering
    \includegraphics[width=\textwidth]{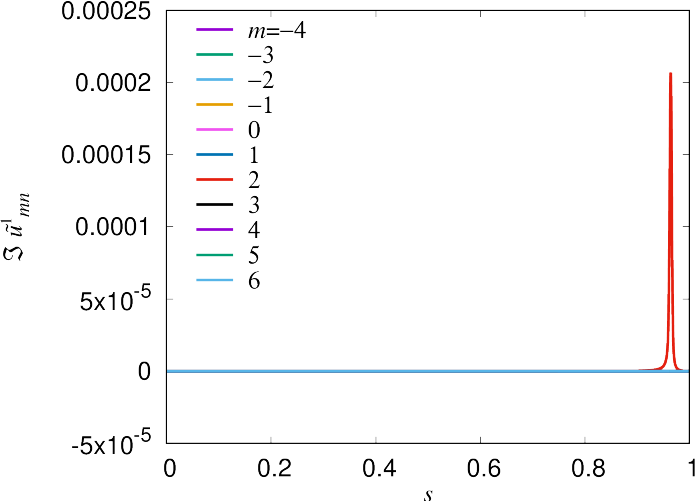}
%    \subcaption{$\omega_{\mathrm{mp}} / \omega_{\mathrm{A}} = 10^{-6} \rmi$.}
    \subcaption{$\omega_{\mathrm{mp}} \tau_{\mathrm{A}} = 10^{-6} \rmi$.}
    \label{subfig:s-up1i-omgmp1m6}
  \end{minipage}
  \begin{minipage}[t]{0.45\textwidth}
    \centering
    \includegraphics[width=\textwidth]{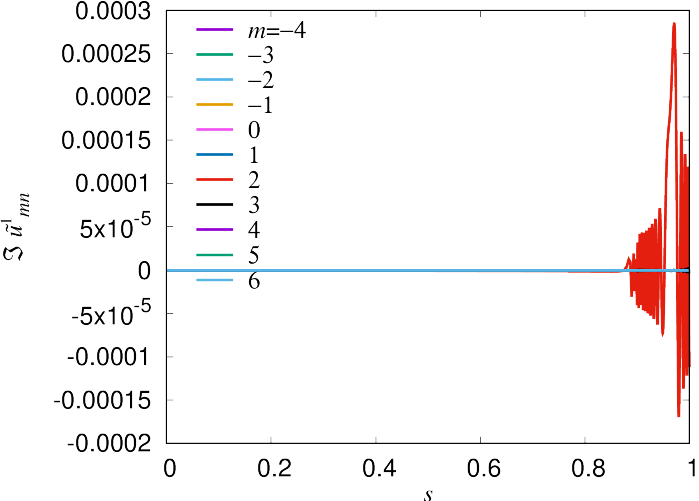}
%    \subcaption{$\omega_{\mathrm{mp}} / \omega_{\mathrm{A}} = - 10^{-4} \rmi$.}
    \subcaption{$\omega_{\mathrm{mp}} \tau_{\mathrm{A}} = - 10^{-4} \rmi$.}
    \label{subfig:s-up1i-omgmpm1m4}
  \end{minipage}
  \begin{minipage}[t]{0.45\textwidth}
    \centering
    \includegraphics[width=\textwidth]{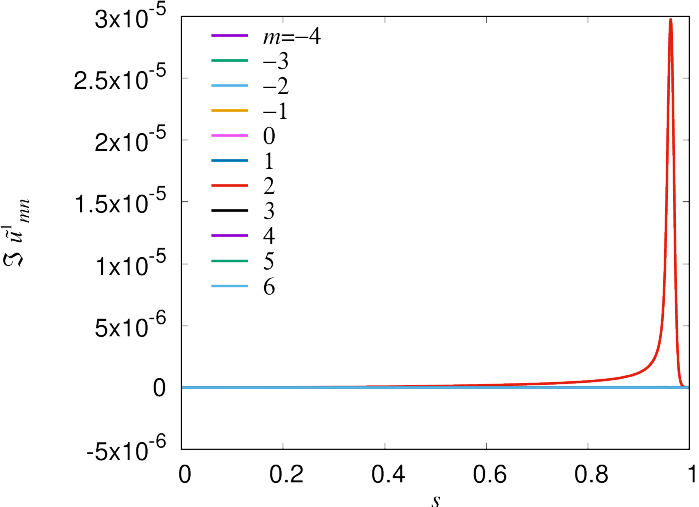}
%    \subcaption{$\omega_{\mathrm{mp}} / \omega_{\mathrm{A}} = 10^{-4} \rmi$.}
    \subcaption{$\omega_{\mathrm{mp}} \tau_{\mathrm{A}} = 10^{-4} \rmi$.}
    \label{subfig:s-up1i-omgmp1m4}
  \end{minipage}
  \caption{
Radial profiles of Fourier components of normalized 
$\Im \, \tilde{u}^{1}$ against normalized minor radius $s$.
Rapid oscillations appeared for $\Im \, \omega_{\mathrm{mp}} < 0$,
while smooth profiles were obtained $\Im \, \omega_{\mathrm{mp}} > 0$.
 }
  \label{fig:s-up1i}
\end{figure}

\begin{figure}[h]
  \begin{minipage}[t]{0.45\textwidth}
    \centering
    \includegraphics[width=\textwidth]{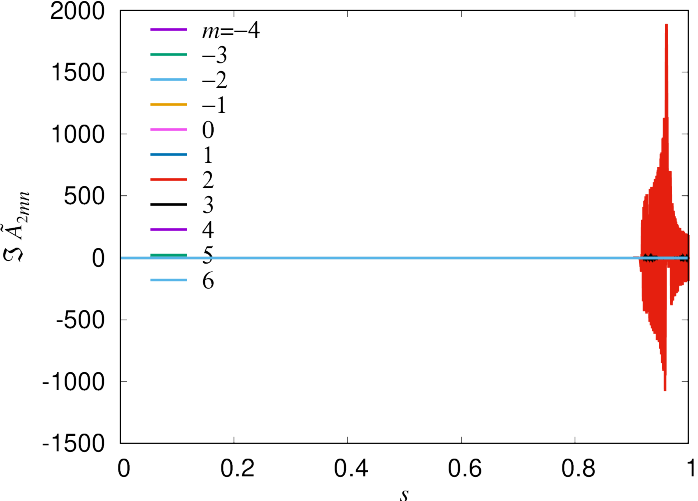}
%    \subcaption{$\omega_{\mathrm{mp}} / \omega_{\mathrm{A}} = - 10^{-6} \rmi$.}
    \subcaption{$\omega_{\mathrm{mp}} \tau_{\mathrm{A}} = - 10^{-6} \rmi$.}
    \label{subfig:s-up1i-omgmpm1m6}
  \end{minipage}
  \begin{minipage}[t]{0.45\textwidth}
    \centering
    \includegraphics[width=\textwidth]{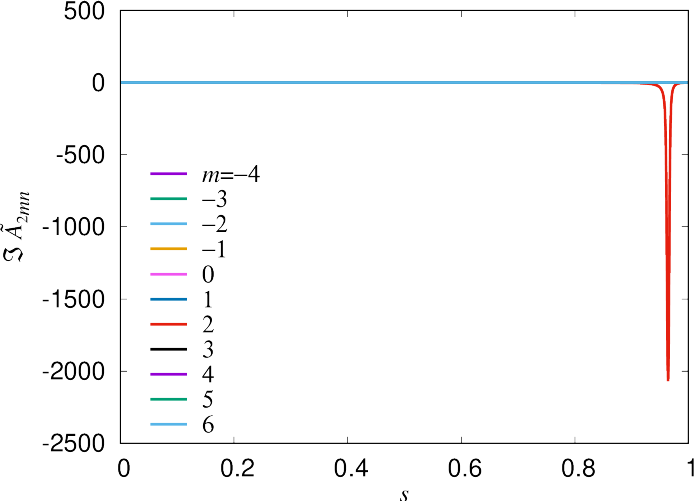}
%    \subcaption{$\omega_{\mathrm{mp}} / \omega_{\mathrm{A}} = 10^{-6} \rmi$.}
    \subcaption{$\omega_{\mathrm{mp}} \tau_{\mathrm{A}} = 10^{-6} \rmi$.}
    \label{subfig:s-up1i-omgmp1m6}
  \end{minipage}
  \begin{minipage}[t]{0.45\textwidth}
    \centering
    \includegraphics[width=\textwidth]{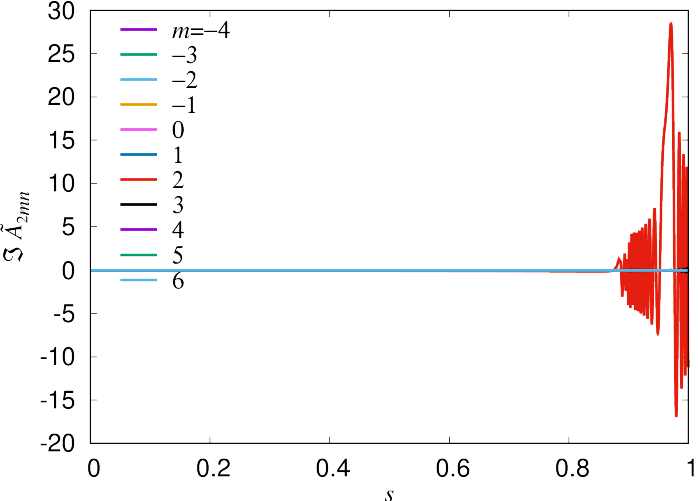}
%    \subcaption{$\omega_{\mathrm{mp}} / \omega_{\mathrm{A}} = - 10^{-4} \rmi$.}
    \subcaption{$\omega_{\mathrm{mp}} \tau_{\mathrm{A}} = - 10^{-4} \rmi$.}
    \label{subfig:s-up1i-omgmpm1m4}
  \end{minipage}
  \begin{minipage}[t]{0.45\textwidth}
    \centering
    \includegraphics[width=\textwidth]{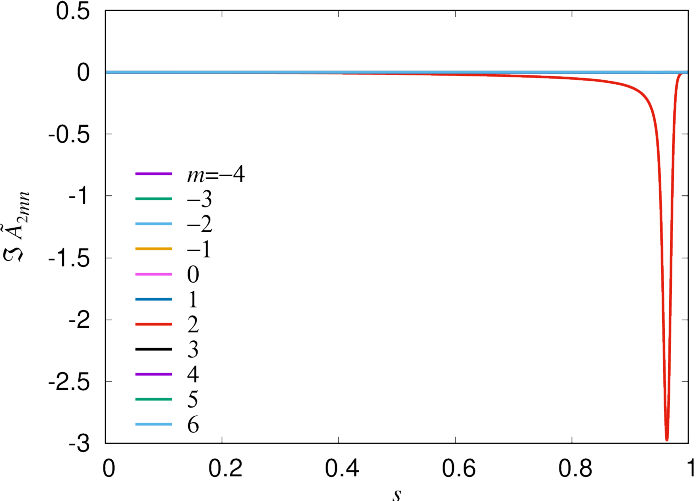}
%    \subcaption{$\omega_{\mathrm{mp}} / \omega_{\mathrm{A}} = 10^{-4} \rmi$.}
    \subcaption{$\omega_{\mathrm{mp}} \tau_{\mathrm{A}} = 10^{-4} \rmi$.}
    \label{subfig:s-up1i-omgmp1m4}
  \end{minipage}
  \caption{
Radial profiles of Fourier components of normalized
$\Im \, \tilde{A}_{2}$ against normalized minor radius $s$.
Rapid oscillations appeared for $\Im \, \omega_{\mathrm{mp}} < 0$,
while smooth profiles were obtained $\Im \, \omega_{\mathrm{mp}} > 0$
as in Fig.~\ref{fig:s-up1i}.
 }
  \label{fig:s-Ab2i}
\end{figure}

We adopted a variety of 
$\omega_{\mathrm{mp}} \neq 0$, however,
we show typical results with pure imaginary 
%$\omega_{\mathrm{mp}} / \omega_{\mathrm{A}} = \pm 10^{-6} \rmi$
$\omega_{\mathrm{mp}} \tau_{\mathrm{A}} = \pm 10^{-6} \rmi$
and $\pm 10^{-4} \rmi$, 
%where $\omega_{\mathrm{A}}$ is the Alfv\'en frequency.
where $\tau_{\mathrm{A}}$ is the Alfv\'en time defined by 
$a / V_{\mathrm{A}}$ with $a$ and $V_{\mathrm A}$ being 
the minor radius and the Alfv\'en velocity on the magnetic axis, respectively.
As an example, Figures~\ref{fig:s-up1i} and \ref{fig:s-Ab2i} show
the radial profiles 
of Fourier components of normalized $\Im \, \tilde{u}^{1}$ 
and $\Im \, \tilde{A}_{2}$, respectively, 
against the normalized minor
radius $s$.  The $q=2$ surface exists at 
$s \simeq 0.964$.  
We observe that the $m=2$ component of $\Im \, \tilde{u}^{1}$
and $\Im \, \tilde{A}_{2}$
rapidly oscillate in $s$ for $\Im \, \omega_{\mathrm{mp}} < 0$
around the $q = 2$ surface,
while they do not for $\Im \, \omega_{\mathrm{mp}} > 0$.

The oscillatory radial profiles of $\Im \, \tilde{u}^{1}$
and $\Im \, \tilde{A}_{2}$
changed depending on the radial mesh size 
for $\Im \, \omega_{\mathrm{mp}} < 0$.
Therefore, the numerical results for $\Im \, \omega_{\mathrm{mp}} < 0$
are unreliable.  
The radial profiles of $\Im \, \tilde{u}^{1}$ 
and $\Im \, \tilde{A}_{2}$ did not change 
by the radial mesh size for $\Im \, \omega_{\mathrm{mp}} > 0$.

It is natural that the radial width around the peaks of the $m=2$ component
of $\Im \, \tilde{u}^{1}$ and $\Im \, \tilde{A}_{2}$ become narrower and
the peaks 
become higher as 
$\Im \, \omega_{\mathrm{mp}}$ is decreased; 
In the limit of $\Im \, \omega_{\mathrm{mp}} \rightarrow 0$,
perturbed velocity field should become zero 
since the perturbed equilibrium must also be static, and it can remain
only in a very thin region around the $q=2$ rational surface. 
Also the perturbed vector potential must localize in a very thin region
around the $q=2$ surface so that the shielding current flows on the $q=2$ surface.

\section{Toy model analysis}
\label{sec:toyModelAnalysis}

In Sec.~\ref{sec:numericalProblem}, we showed a numerical problem
on how to set non-zero $\omega_{\mathrm{mp}}$ for static and zero-beta
tokamak equilibria.  
This section introduces a toy model for the plasma response problem
to interpret the numerical problem and to examine a practical
resolution.
The toy model is constructed as simple as possible,
as it possesses only a discrete spectrum unlike realistic tokamak equilibria
with magnetic shear.  However, the toy model captures an essential
aspect of the plasma response calculations where singularity arises due
to resonance. 
We discuss the relation between the Laplace transform analysis of the
toy model and the results by RESTOK in Sec.~\ref{subsec:discussionResponseCalculation}.

\subsection{Setting}
\label{subsec:setting}

\begin{figure}[h]
 \centering 
 \includegraphics[width=0.3\textwidth]{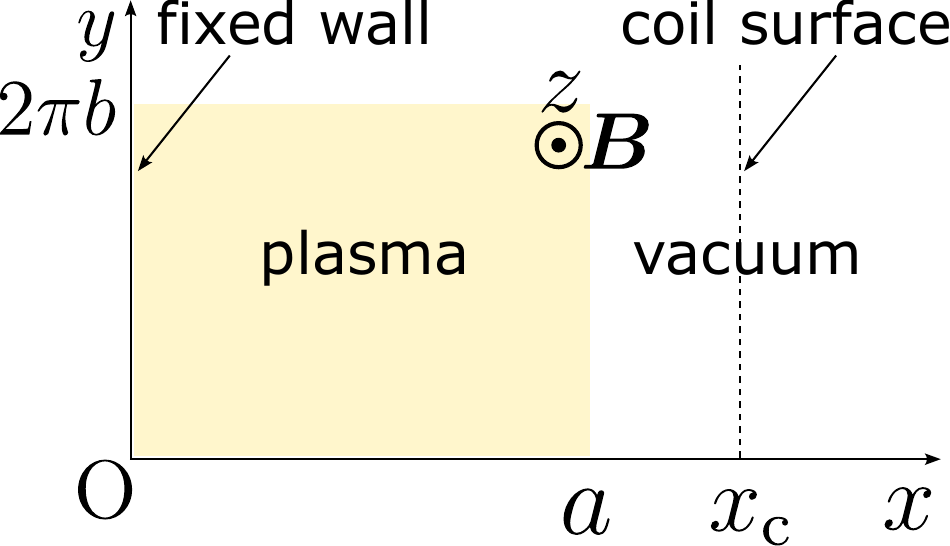}
\caption{Geometry of the toy model.}
\label{fig:toyModelGeometry}
\end{figure}

Let us consider a slab plasma 
occupying a region with
$0 \leq x \leq a$, $0 \leq y \leq 2 \pi b$, and a unit length in $z$
direction in the Cartesian coordinate system $(x,y,z)$.
%We assume periodicity in $y$, and uniformity in $z$.
A uniform magnetic field exists in the $z$ direction.
A perfectly conducting wall is placed at $x=0$,
and a vacuum region extends at $x > a$.
A coil surface is assumed at $x = x_{\mathrm{c}} > a$ 
on which a surface current flows to produce a magnetic perturbation.
The geometry is shown in Fig~\ref{fig:toyModelGeometry}.

The plasma response field is assumed to be independent in $z$, 
and is periodic in $y$ so that the perturbation is assumed to 
have $\rme^{\rmi m y / b}$ dependence.

\subsection{Governing equation of toy model}
\label{subsec:governingEq}

In the plasma region, let us adopt a simple wave equation 
\begin{equation}
 \frac{1}{\vA^{2}} \frac{\pd^{2} B_{x1}}{\pd t^{2}}
- \bigtriangleup B_{x1}
- D B_{x1}
= 0,
\label{eq:Bx1Eq}
\end{equation}
where 
$B_{x1}(\vr, t)$ is an $x$ component of the magnetic field of the wave, 
$\vr$ denotes a position, 
$\bigtriangleup$ is the Laplacian, 
$\vA = \mathrm{const.}$ is the Alfv\'en velocity, 
$D = \mathrm{const.}$ is an artificially introduced parameter that can
induce instability.
By substituting 
$B_{x1}(\vr, t) =  B_{x}(x, t) \rme^{\rmi \hat{m} y}$ 
%\begin{equation}
% B_{x1}(\vr, t)
%=
% B_{x}(x, t) \rme^{\rmi m y}
%\label{eq:Bx}
%\end{equation}
into Eq.~(\ref{eq:Bx1Eq}) where $\hat{m} := m / b$, we obtain 
\begin{equation}
 \frac{1}{\vA^{2}} \frac{\pd^{2} B_{x}}{\pd t^{2}}
- \left( \frac{\pd^{2}}{\pd x^{2}} - \hat{m}^{2} + D \right) B_{x}
= 0.
\label{eq:BxEq}
\end{equation}

In the vacuum region, 
from the $z$ component of the Amp\`ere's law $\rot \vB = \vzero$
and $\div \vB = 0$, 
we obtain 
\begin{equation}
 \left(
   \frac{\pd^{2}}{\pd x^{2}} - \hat{m}^{2}  
 \right)
 B_{x} = 0,
\label{eq:LapBx=0}
\end{equation}
where $B_{x1}(\vr, t) =  B_{x}(x, t) \rme^{\rmi \hat{m} y}$ is used again.

\subsection{Boundary condition}
\label{subsec:boundaryCondition}

The boundary conditions are 
\begin{alignat}{3}
& x = 0
&\, : \quad&
B_{x} = 0,
\label{eq:bdc0}
\\
& x = a
&\, : \quad&
B_{x} 
\text{  is continuous},
\label{eq:bdca1}
\\
& 
&&
\frac{\pd B_{x}}{\pd x}
\text{  is continuous},
\label{eq:bdca2}
\\
&
x = x_{\mathrm{c}}
&\, : \quad&
B_{x} 
\text{  is continuous},
\label{eq:bdcxc1}
\\
&&&
 \frac{\pd B_{x}}{\pd x}(x_{\mathrm{c}}+0, t)
-\frac{\pd B_{x}}{\pd x}(x_{\mathrm{c}}-0, t)
=
 -\rmi \hat{m} K(t),
\label{eq:bdcxc2}
\\
& x \rightarrow \infty
&\, : \quad&
B_{x} \rightarrow 0 ,
\label{eq:bdcinf}
\end{alignat}
where a surface current in the $z$ direction
\begin{equation}
 K_{z}(y, t)
=
 K(t) \rme^{\rmi \hat{m} y}
\label{eq:coilCurrent}
\end{equation}
at the coil surface $x = x_{\mathrm{c}}$ is assumed.
In Eq.~(\ref{eq:bdcxc2}), $\div \vB = 0$ was used to relate $B_{y}$ and 
$\frac{\pd B_{x}}{\pd x}$.
Note that 
the vacuum permeability,
which should appear in Eq.~(\ref{eq:bdcxc2}) in physical dimension,
disappeared by normalizing the equations appropriately.

\subsection{Response analysis via Laplace transform}
\label{subsec:LaplaceTransformResponse}

The Laplace transform of $B_{x}(x,t)$ is defined by
\begin{equation}
 \tilde{B}_{x}(x, s)
:=
 \int_{0}^{\infty} \rme^{-st} B_{x}(x, t) \td t,
 \label{eq:tBx}
\end{equation}
where 
$s$ is the Laplace parameter (not the radial coordinate in this 
Sec.~\ref{sec:toyModelAnalysis}).
The governing equations in the plasma 
(\ref{eq:BxEq}) and in the vacuum (\ref{eq:LapBx=0}) 
are Laplace transformed to yield
\begin{align}
&
 \frac{1}{\vA^{2}} 
 \left(
   - \frac{\pd B_{x}}{\pd t}(x, 0)
   - s B_{x}(x, 0)
   + s^{2} \tilde{B}_{x}
 \right)
- \left( \frac{\pd^{2}}{\pd x^{2}} - \hat{m}^{2} + D \right) 
  \tilde{B}_{x}
= 0,
\label{eq:BxEq-L}
\\
&
 \left(
   \frac{\pd^{2}}{\pd x^{2}} - \hat{m}^{2}  
 \right)
 \tilde{B}_{x} 
= 0,
\label{eq:LapBx=0-L}
\end{align}
respectively.
Here, 
$\dis{ \frac{\pd B_{x}}{\pd t}(x, 0) }$ and 
$B_{x}(x, 0)$ are initial conditions of 
$\dis{ \frac{\pd B_{x}}{\pd t} }$ and $B_{x}$, respectively.

In the following, let us assume that the initial conditions 
are $\dis{ \frac{\pd B_{x}}{\pd t}(x, 0) = 0 }$
and $B_{x}(x, 0) = 0$.
It is straightforward to include nonzero initial conditions,
although the calculations become lengthy.

The solution to Eq.~(\ref{eq:BxEq-L}) in the region 
$0 \leq x \leq a$
satisfying the boundary 
condition~(\ref{eq:bdc0}) is 
\begin{equation}
 \tilde{B}_{x}(x, s)
=
 c_{1}(s) \sin k x,
\label{eq:plasmaBxResponse-L}
\end{equation}
where 
\begin{equation}
 k(s) := \sqrt{ -\hat{m}^{2} + D - \frac{s^{2}}{v_{\mathrm{A}}^{2}} }.
 \label{eq:k-L}
\end{equation}
Similarly, the solution 
to Eq.~(\ref{eq:tBx}) in the region $a < x < x_{\mathrm{c}}$ is given by
\begin{equation}
 \tilde{B}_{x}(x, s)
=
 c_{2+}(s) \rme^{\hat{m}x}
+c_{2-}(s) \rme^{-\hat{m}x},
\label{eq:vacuum2BxResponse-L}
\end{equation}
while in the region $x > x_{\mathrm{c}}$,
\begin{equation}
 \tilde{B}_{x}(x, s)
=
c_{3}(s) \rme^{-\hat{m}x}
\label{eq:vacuum3BxResponse-L}
\end{equation}
that satisfies the boundary condition~(\ref{eq:bdcinf}).

These solutions are connected through the remaining boundary
conditions.
By Laplace transform of 
Eqs.~(\ref{eq:bdca1}) and (\ref{eq:bdca2}),
$\tilde{B}_{x}$ and $\pd \tilde{B}_{x} / \pd x$ are continuous at $x=a$.
Similarly, 
$\tilde{B}_{x}$ is continuous at $x = x_{\mathrm{c}}$.
The other boundary condition at $x = x_{\mathrm{c}}$, 
Eq~(\ref{eq:bdcxc2}), becomes
\begin{equation}
 \frac{\pd \tilde{B}_{x}}{\pd x}(x_{\mathrm{c}}+0, s)
-\frac{\pd \tilde{B}_{x}}{\pd x}(x_{\mathrm{c}}-0, s)
=
 -\rmi \hat{m} \tilde{K}(s),
\label{eq:bdcxc2-L} 
\end{equation}
where
\begin{equation}
 \tilde{K}(s)
=
 \int_{0}^{\infty} \rme^{-st} K(t) \,\td t.
\end{equation}

By using these boundary conditions, 
the coefficient $c_{1}$ is determined as 
\begin{equation}
 c_{1}
=
 \frac{\rmi \tilde{K} \rme^{-\hat{m} (x_{\mathrm{c}} - a)}}
      { \sin k a + \frac{k}{\hat{m}} \cos k a },
\label{eq:c1Response-L}
\end{equation}
and the others $c_{2+}$, $c_{2-}$ and $c_{3}$ 
in terms of $c_{1}$ as
\begin{align}
 c_{2+}
&=
 \frac{1}{2}
 \left( \sin k a + \frac{k}{\hat{m}} \cos k a
 \right) \rme^{- \hat{m} a} c_{1},
\label{eq:c2+Response-L}
\\
 c_{2-}
&=
 \frac{1}{2}
 \left( \sin k a - \frac{k}{\hat{m}} \cos k a
 \right) \rme^{\hat{m} a} c_{1},
\label{eq:c2-Response-L}
\\
 c_{3}
&=
 \frac{1}{2} \rme^{\hat{m} x_{\mathrm{c}}}
 \left(
   \left( \sin k a + \frac{k}{\hat{m}} \cos k a \right) 
   \rme^{\hat{m} (x_{\mathrm{c}} - a)}
 + \left( \sin k a - \frac{k}{\hat{m}} \cos k a \right) 
   \rme^{-\hat{m} (x_{\mathrm{c}} - a)}
 \right)
 c_{1}.
\label{eq:c3Response-L}
\end{align}
Note that these coefficients depend on $s$ through 
$\tilde{K}(s)$ and $k(s)$.

Now, let us assume the time dependence of $K(t)$ as
\begin{equation}
 K(t) = K_{\mathrm{mp}} \rme^{-\rmi \omega_{\mathrm{mp}} t},
\label{eq:KResponse}
\end{equation}
%Then the Laplace transform of Eq.~(\ref{eq:KResponse}) gives us
to yield
\begin{equation}
 \tilde{K}(s)
=
 \frac{K_{\mathrm{mp}}}{s + \rmi \omega_{\mathrm{mp}}}.
\label{eq:KResponse-L}
\end{equation}

The inverse Laplace transform gives us 
the solution in the plasma region as 
\begin{equation}
 B_{x}(x, t)
=
 \frac{1}{2 \pi}
 K_{\mathrm{mp}} 
 \rme^{-\hat{m} (x_{\mathrm{c}} - a)}
 \int_{\sigma - \rmi \infty}^{\sigma - \rmi \infty}
 \frac{ \rme^{st} \sin k x }
      { ( \sin k a + \frac{k}{\hat{m}} \cos k a ) ( s + \rmi \omega_{\mathrm{mp}} ) }
 \, \td s.
\label{eq:Bx-L-1}
\end{equation}
Here, $\sigma$ is a real number that is larger than real parts of every
pole of the integrand.
Note again that $k$ is a function of $s$.

The factor $\left( \sin k a + \frac{k}{\hat{m}} \cos k a \right)$
in the denominator of the integrand
of Eq.~(\ref{eq:Bx-L-1})
vanishes when $k$ satisfies the eigenmode
condition
~(\ref{eq:kEigenmode})
as described in Appendix~\ref{subsec:eigenmodeAnalysis}.
In the present toy model, eigenvalues $\omega_{i}$ are discrete.
Let us number $k$ satisfying the eigenmode
condition~(\ref{eq:kEigenmode}) from smaller one as 
$k_{i}, \, i = 1, 2, \ldots$.
Let us also define 
\begin{equation}
 \omega_{i \pm}
:=
\pm \sqrt{ v_{\mathrm{A}}^{2} ( k_{i}^{2} + \hat{m}^{2} - D ) }
\label{eq:eigenfrequencyResponse-L}
\end{equation}
as well as $s_{i \pm} = -\rmi \omega_{i \pm}$.  
The double signs correspond in the same order.
A $k_{i}$ satisfying the eigenmode
condition~(\ref{eq:kEigenmode}) corresponds to eigenvalues 
$\pm \omega_{i}$.

Let us approximate the factor 
$\left( \sin k a + \frac{k}{\hat{m}} \cos k a \right)$
around $s = s_{i p}$ where $p$ takes $+$ or $-$ here.
Substituting $s = s_{i p} + \varDelta s_{i p}$ into Eq.~(\ref{eq:k-L})
for sufficiently small $| \varDelta s_{i p} |$,
we obtain 
\begin{align}
 k 
&\simeq 
k_{i} + \varDelta k_{i p},
\\
 \varDelta k_{i p}
&=
 - \frac{k_{i} s_{ip}}{k_{i}^{2} v_{\mathrm{A}}^{2}} \varDelta s_{i p}.
 \label{eq:varDeltak1i-L}
\end{align}
Further, substituting $k \simeq k_{i} + \varDelta k_{i p}$, we obtain
\begin{align}
 \sin k a + \frac{k}{\hat{m}} \cos k a
&\simeq
 \varDelta k_{ip} a
 \left(
   1 + \frac{k_{i}^{2}}{\hat{m}^{2}} + \frac{1}{\hat{m} a}
 \right)
 \cos k_{i} a
\nonumber
\\
&=
 - \frac{k_{i} a s_{ip}}{k_{i}^{2} v_{\mathrm{A}}^{2}} \varDelta s_{i p}
 \left(
   1 + \frac{k_{i}^{2}}{\hat{m}^{2}} + \frac{1}{\hat{m} a}
 \right)
 \cos k_{i} a.
\end{align}
Since $\varDelta s_{ip} = s - s_{ip}$, 
this yields a pole at $s = s_{ip}$.

The $s$ dependence of the term $\sin k x$ 
in the numerator of the integrand of Eq.~(\ref{eq:Bx-L-1}) does not
yield a pole.  This is obvious by substituting 
$k \simeq k_{i} + \varDelta k_{i p}$ into 
$\sin k x$.

Let us first consider a case where 
$\omega_{\mathrm{mp}}$ is set so that it does not coincide with 
any eigenfrequency $\omega_{i}$.
By assuming that poles of the integrand of Eq.~(\ref{eq:Bx-L-1})
are well separated each other, let us calculate the contribution from each
simple pole separately.  The inverse Laplace transform 
(\ref{eq:Bx-L-1}) gives us 
\begin{align}
 B_{x}(x, t)
=
 \rmi K_{\mathrm{mp}} \rme^{-\hat{m} (x_{\mathrm{c}} - a)} 
&
 \left(
 \frac{\rme^{-\rmi \omega_{\mathrm{mp}} t}
       \sin k_{\mathrm{mp}} x}
      { \sin k_{\mathrm{mp}} a + \frac{k_{\mathrm{mp}}}{\hat{m}} 
        \cos k_{\mathrm{mp}} a }
 \right.
\nonumber
\\
&
 \left.
\quad
-
\sum_{i,p}
 \frac{ k_{i} v_{\mathrm{A}}^{2} }{ a \omega_{ip} }
 \frac{ \rme^{-\rmi \omega_{i} t}
        \sin k_{\mathrm{i}} x }
      { ( \omega_{\mathrm{mp}} - \omega_{ip} ) 
         \left(
           1 + \frac{k_{i}^{2}}{\hat{m}^{2}} + \frac{1}{\hat{m} a}
         \right)
           \cos k_{i} a }
 \right),
\label{eq:Bx-L-noResonance}
\end{align}
where 
$k_{\mathrm{mp}} := \sqrt{ \omega_{\mathrm{mp}}^{2} / v_{\mathrm{A}}^{2}
- \hat{m}^{2} + D}$ as given in Eq.~(\ref{eq:kResponse}).
If we neglect all contributions from the poles of eigenmodes, 
only the first term of Eq.~(\ref{eq:Bx-L-noResonance}) remains.

Next, let us consider a case where 
$\omega_{\mathrm{mp}}$ is set to coincide with one of the eigenvalues
$\omega_{ip}$; the magnetic perturbation is in resonance with an
eigenmode.  The resonance yields $t \, \rme^{-\rmi \omega_{\mathrm{mp}} t}$
time dependence as the well known problem of the forced harmonic
oscillator.  
In fact, if we neglect all contributions from the poles other than 
$s = - \rmi \omega_{\mathrm{mp}} = - \rmi \omega_{i}$, 
the pole of order 2 
%in the integrand of Eq.~(\ref{eq:Bx-L-1}) 
gives us 
\begin{equation}
 B_{x}(x, t)
\simeq
 K_{\mathrm{mp}}
 \rme^{-\hat{m} (x_{\mathrm{c}} - a)}
 \frac{k_{\mathrm{mp}} v_{\mathrm{A}}^{2}}
      {a \, \omega_{\mathrm{mp}}}
 \frac{ \sin k_{\mathrm{mp}} x }
      { \left(
           1 + \frac{k_{\mathrm{mp}}^{2}}{\hat{m}^{2}} + \frac{1}{\hat{m} a}
           \right)
           \cos k_{\mathrm{mp}} a
      }
 t \rme^{-\rmi \omega_{\mathrm{mp}} t},
\label{eq:Bx-L-resonance}
\end{equation}
where $k_{\mathrm{mp}} = k_{i}$.

\section{Linear response calculations by RESTOK}
\label{sec:linearResponse}

\subsection{Discussion on response calculations}
\label{subsec:discussionResponseCalculation}

By considering the Laplace transform analysis of the toy model
in Sec.~\ref{sec:toyModelAnalysis},
let us examine how to set $\omega_{\mathrm{mp}}$ 
in the response calculations using RESTOK.
As shown in Sec.~\ref{sec:numericalProblem},
we pointed out that $\omega_{\mathrm{mp}} = 0$ cannot be set 
for static and zero-beta equilibria for example.
We also showed the unreliable numerical results 
for the static and zero-beta equilibrium when 
$\Im \, \omega_{\mathrm{mp}} < 0$ is given in RESTOK.

Firstly, we point out that 
a solution with the resonant-type time dependence 
$t \, \rme^{-\rmi \omega_{\mathrm{mp}} t}$,
as Eq.~(\ref{eq:Bx-L-resonance}) of the toy model, 
must not be obtained by RESTOK where 
the $\rme^{-\rmi \omega_{\mathrm{mp}} t}$
time dependence is assumed for the perturbed quantities in RESTOK. 
Physically, the non-exponential time dependence should also occur in tokamak
plasmas when the given frequency of the magnetic perturbation 
$\omega_{\mathrm{mp}}$
coincides with any frequency in the Alfv\'en spectra.
Therefore, we have to choose $\omega_{\mathrm{mp}}$ to be different from 
any frequency in the Alfv\'en spectra.
This is consistently understood from the definition of the Alfv\'en
spectra; because 
the matrix $( -\rmi \omega_{\mathrm{mp}} \mathsf{B} - \mathsf{A} )$ 
cannot be inverted when $\omega_{\mathrm{mp}}$ satisfies 
the eigenmode condition 
$( -\rmi \omega_{\mathrm{mp}} \mathsf{B} - \mathsf{A} ) v = 0$ for 
non-zero $v$.  

The absence of the inverse of 
$( -\rmi \omega_{\mathrm{mp}} \mathsf{B} - \mathsf{A} )$
is also true when $\omega_{\mathrm{mp}}$ coincides with a frequency in
the Alfv\'en continuum.
Within the ideal MHD, the Alfv\'en continuum usually exists, and it 
extends to $\omega = 0$ on the real $\omega$ axis.  
Thus, setting $\omega_{\mathrm{mp}} = 0$ must be avoided.
Generally, for a stable plasma, $\omega_{\mathrm{mp}}$ without any
resonance with the Alfv\'en modes can be realized when 
$\Im \, \omega_{\mathrm{mp}} > 0$ is taken, 
or at the unstable side of the complex $\omega$ plane.
This observation supports the numerical results 
presented in Figs.~\ref{fig:s-up1i} and \ref{fig:s-Ab2i}.

A case where a purely real $\omega_{\mathrm{mp}} \neq 0$ is set,
however, 
may be tractable for ideal plasmas empirically. 
Schematically, 
the Alfv\'en resonance is expressed 
by $\omega = \pm \vk \cdot \vB / \sqrt{\muo \rho}$,
and $\omega = 0$ is the resonant frequency at the rational surface.
Here, $\vk$ is the wave vector.  
If $\omega$ is real and finite, the resonance occurs at two resonant
surfaces in between them the rational surface locates. 
A purely real $\omega_{\mathrm{mp}} \neq 0$ corresponds to this
situation.  
For a rotating equilibrium, the resonance condition may be expressed
schematically as 
$(\omega_{\mathrm{mp}} - \vk \cdot \vu)^{2} - ( \vk \cdot \vB )^{2} 
/ (\muo \rho) = 0$.
Then the resonance splits into two resonant surfaces 
even if $\omega_{\mathrm{mp}} = 0$.

If the resistivity is included, the 
Alfv\'en continuum is broken into many discrete eigenmodes 
at the stable side of the complex $\omega$ plane.  
Moreover, it was proven that 
the entire half-annulus $|\omega|^{2} = | \vk \cdot \vB |^{2} / ( \muo \rho )$
with $\Im \, \omega < 0$ (stable side) on the complex $\omega$ plane 
is included in the $\epsilon$-pseudospectrum for sufficiently small
resistivity under the assumption that the ideal Alfv\'en continuum does
not extend to $\omega = 0$\cite{Borba-1994}. 
The eigenmodes in the half-annulus cannot be distinguished numerically.  
If the ideal Alfv\'en continuum extends to $\omega = 0$ where a rational
surface exists as usual in tokamak plasmas, there
is no such proof as far as the authors know.  
However it seems natural to guess that the
half-annulus of the $\epsilon$-pseudospectrum is replaced by a
half-disk at the stable side on the complex $\omega$ plane.
Therefore, 
if we set pure imaginary $\omega_{\mathrm{mp}}$ with 
small negative imaginary part in RESTOK,
it is likely in the $\epsilon$-pseudospectrum. 
Therefore, the magnetic perturbation with $\Im \, \omega_{\mathrm{mp}} <
0$ is in resonance with the Alfv\'en modes in a numerical sense. 
This caused the unreliable results with the oscillatory behavior
observed in Figs.~\ref{fig:s-up1i} and \ref{fig:s-Ab2i}.

Summarizing, $\omega_{\mathrm{mp}}$ should be taken to be different from
any frequency in the Alfv\'en spectra or in the $\epsilon$-pseudospectra
in resistive plasmas.  This can be realized 
if $\Im \, \omega_{\mathrm{mp}} > 0$ is set for stable plasmas, in which
the spectra does not extend to the region with $\Im \, \omega > 0$.  
However, the magnitude of $\Im \, \omega_{\mathrm{mp}}$ should be taken
small enough if we try to simulate a static magnetic perturbation often
adopted in experiments.

\subsection{Ideal linear response}
\label{subsec:idealLinearResponse}

\begin{figure}[h]
 \centering 
 \includegraphics[width=0.7\textwidth]{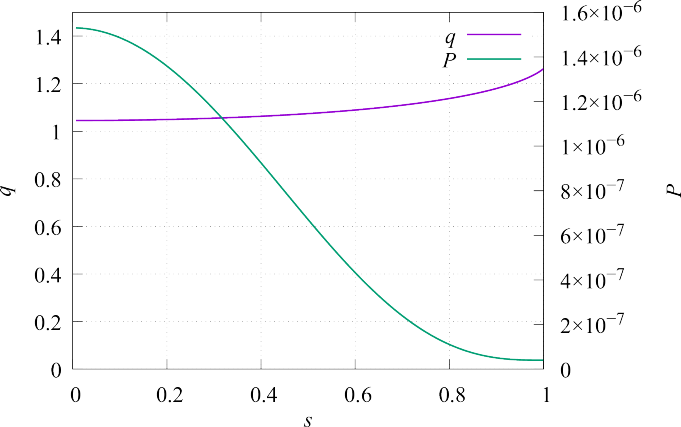}
\caption{The safety factor $q$ and the pressure $P$ profiles.  The horizontal
 axis label $s$ is the square root of the normalized poloidal flux.}
\label{fig:s-q-P}
\end{figure}

This section presents results of ideal MHD linear response analyses,
especially excitation of a stable ideal kink mode.
An equilibrium with its aspect ratio $A = 40$ and circular cross section
was calculated by MEUDAS.\cite{Azumi-MEUDAS}
The equilibrium safety factor and the pressure profiles are shown in 
Fig.~\ref{fig:s-q-P}.  The horizontal axis is 
the square root of the normalized poloidal flux 
$s := \sqrt{ ( \psi - \psi_{0} ) / ( \psi_{a} - \psi_{0} ) }$,
where $\psi$ is the poloidal flux function, and 
the subscripts $0$ and $a$ denote values at the magnetic axis 
and the plasma edge, respectively.
There is no resonant surface for the toroidal mode number $n=1$.
The pressure is taken to be almost zero.

The equilibrium is unstable against the $n=1$ ideal external kink mode 
under no-wall condition, of which dominant poloidal mode number is
$m=2$, 
and become stable when the perfectly conducting wall is placed 
at $1 \leq r_{\mathrm{w}} / a < 1.55$,
where $r_{\mathrm{w}}$ is the wall position and 
$a$ is the plasma minor radius.

A $(m,n)=(2,1)$ magnetic perturbation with a finite frequency was
applied to the plasma so as to excite the stable kink mode.
The perfectly conducting wall is placed at $r_{\mathrm{w}} / a < 1.55$.
Suppose a wall position is specified, and the frequency of the magnetic
perturbation $\omega_{\mathrm{mp}}$ is swept.  
%When the applied frequency comes sufficiently
%close to the frequency of the stable kink mode, we obtain amplification
%of the response field.  
As discussed in 
Sec.~\ref{subsec:discussionResponseCalculation}, 
the calculation fails if $\omega_{\mathrm{mp}}$ exactly
matches the frequency of the stable kink mode.
In reality, we varied $\omega_{\mathrm{mp}}$ with a finite interval,
and took one $\omega_{\mathrm{mp}}$ 
that gave the maximum amplitude of the perturbed field 
as the resonant frequency.
Depending on the wall position, the resonant frequency changes.  
Note that $\Im \, \omega_{\mathrm{mp}} = 0$ was taken for the
calculations. 

\begin{figure}[h]
 \centering 
 \includegraphics[width=0.7\textwidth]{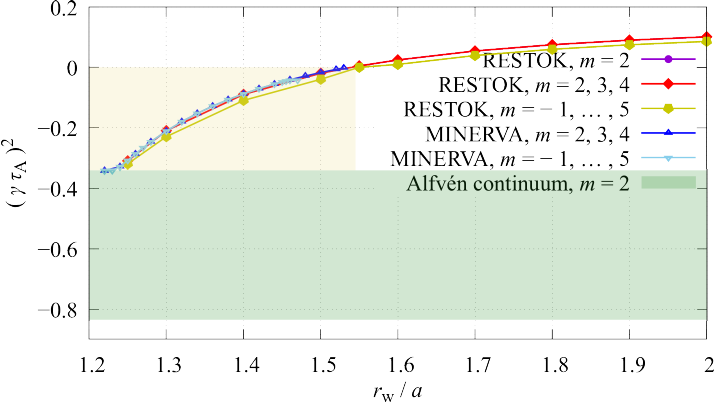}
\caption{Frequency and growth rate of the ideal external kink mode 
 is plotted as $(\gamma \tauA)^{2}$ against the wall radius
 $r_{\mathrm{w}} / a$.  The kink mode is unstable for
 $r_{\mathrm{w}} / a > 1.55$, while stable for 
$r_{\mathrm{w}} / a < 1.55$.  In the range $r_{\mathrm{w}} / a < 1.55$,
the stable kink mode is excited by applying the $(m,n)=(2,1)$ magnetic
 perturbation of which frequency is resonant to the kink mode.}
\label{fig:rext-gamsq-withStableKink+MINERVA}
\end{figure}

Figure~\ref{fig:rext-gamsq-withStableKink+MINERVA} shows 
the obtained resonant frequency, although it 
is plotted as $( \gamma \tauA )^{2}$ where $\gamma = -\rmi \omega$ 
is the growth rate 
and $\tauA$ is defined by $R_{\mathrm{ax}} / V_{\mathrm{A}}$ with 
$R_{\mathrm{ax}}$ and $V_{\mathrm A}$ being 
the major radius of the magnetic axis and the Alfv\'en velocity on the
magnetic axis, respectively.
In the stable cases, $\gamma$ is pure imaginary so that 
$( \gamma \tauA )^{2}$ becomes negative.
The growth rate of the ideal external kink mode is also plotted
at $r_{\mathrm{w}} / a > 1.55$, which was obtained by linear stability
calculations. 
In the figure,
``RESTOK'' and ``MINERVA''\cite{Aiba-2009-MINERVA} 
denote the codes used for the calculations,
and $m$ denotes the poloidal mode number(s) included in the
calculations.  The toroidal mode number is $n=1$.
Note that $\varGamma = 10^{5}$ was set in the RESTOK calculations to
realize the incompressible condition.  The MINERVA calculations were also
performed under the incompressible condition.

The shaded area with light green in 
Fig.~\ref{fig:rext-gamsq-withStableKink+MINERVA}
corresponds to the Alfv\'en continuum for the $(m, n)=(2, 1)$ mode in
the limit of cylindrical geometry.
The shaded area with light yellow is the frequency range where the ideal
external kink mode is stable and the $(m, n)=(2, 1)$ mode is outside the 
Alfv\'en continuum.  Therefore, the point spectra
corresponding to the stable kink mode are expected to exist in this region.

Although we obtained a bit smaller $( \gamma \tauA )^{2}$ in the case 
``RESTOK, $m=-1, \ldots, 5$'', the results by RESTOK reasonably agree
with those by MINERVA. 
The less accurate results by RESTOK with $m=-1, \ldots, 5$ seems to be 
of the Alfv\'en continuum for the $(m, n) = (1, 1)$ mode which ranges
$-4.34\times 10^{-2} \leq ( \gamma \tauA )^{2} \leq -1.87\times 10^{-3}$.
The cases with $m=2, 3, 4$ were chosen to avoid the $(m,n)=(1,1)$ continuum.

\subsection{Resistive linear response}
\label{subsec:resistiveLinearResponse}

Let us consider a large aspect ratio $A=10$ and circular cross section tokamak
equilibrium.  The beta was assumed to be zero, and there was no plasma flow.  
The safety factor $q$
profile was assumed to be
\begin{equation}
 q(r)
 = 
\frac{q_{0}}{ 1 - \frac{r^{2}}{2 a^{2}} }
+ c_{q} \frac{ r - r_{\mathrm{s}} }{a}
\rme^{-(\frac{r - r_{\mathrm{s}}}{L_{q}})^{2}},
\label{eq:q}
\end{equation}
where $r$ is the normalized minor radius,
$q_{0}$ is the safety factor at the magnetic axis,
$r_{\mathrm{s}}$ is the radial position at which the $q$ profile is
modulated, $c_{q}$ and $L_{q}$ control the modulation.
%The first term on the right-hand side corresponds to a parabolic current
%density profile.

\begin{figure}[h]
 \centering 
 \includegraphics[width=0.7\textwidth]{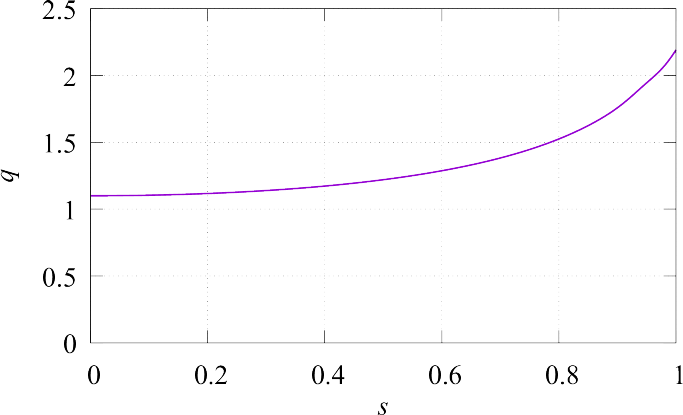}
\caption{The safety factor $q$ profile is plotted as a function of $s$
 which is the square root of the normalized poloidal flux.}
\label{fig:s-q}
\end{figure}

For the numerical calculations in Sec.~\ref{subsec:resistiveLinearResponse},
$q_{0} = 1.1$, $c_{q} = -0.5$, $L_{q} = 0.05 a$ was used,
and $r_{\mathrm{s}} / a = 0.948$ was chosen to be at the $q=2$ surface.
The edge safety factor $q_{a} = 2.2$.
The $q$ profile is shown in Fig.~\ref{fig:s-q}.

Without the $q$ modulation, $c_{q} = 0$, 
this equilibrium is unstable against the tearing mode of which dominant
mode numbers are $(m,n)=(2,1)$. 
The modulation flattens the $q$ profile at the $q=2$ surface, then the
tearing mode becomes stable.

A magnetic perturbation was applied to this equilibrium, 
and the resistive plasma response was calculated numerically. 
For examining frequency dependence of the response, 
we applied the magnetic perturbations with finite real frequencies to
the static equilibrium, instead of using toroidally rotating equilibrium.  
Note that the $\Im \, \omega_{\mathrm{mp}} \tauA = 10^{-6} \rmi$ was taken
because of the reason discussed in
Sec.~\ref{subsec:discussionResponseCalculation},
where $\tauA$ is defined by $a / V_{\mathrm{A}}$ with $a$ and
$V_{\mathrm A}$ being the minor radius and the Alfv\'en velocity on the
magnetic axis, respectively. 

The magnetic perturbation $\tilde{\vB}_{\mathrm{v}} \cdot \hvn$
was given at the coil surface $r_{\mathrm{c}} / a = 1.2$ with 
its Fourier mode numbers $(m,n)=(2,1)$.
Although the toroidal coupling yields $m \neq 2$ modes,
the dominant mode of the response field is $m=2$ which is resonant
with $q=2$ at $s \simeq 0.964$.  There is no resonant surface for the
sidebands $m=1$ and $m=3$. 

\begin{figure}[h]
 \centering 
 \includegraphics[width=0.7\textwidth]{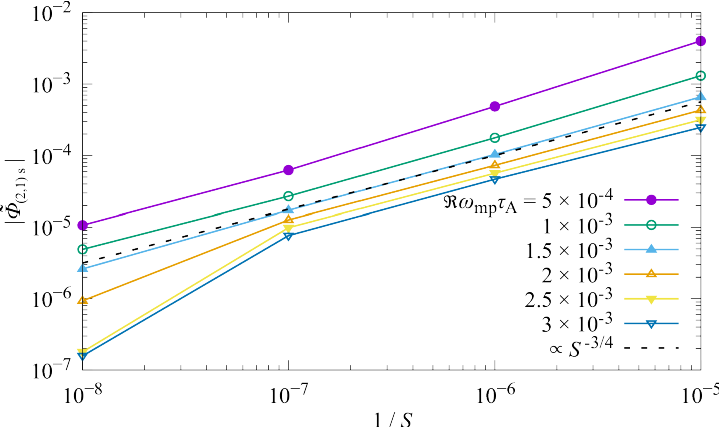}
\caption{The magnitude of the $(m,n)=(2,1)$ component of the
 normalized perturbed magnetic flux at the safety factor $q=2$ surface, 
$| \tilde{\varPhi}_{(2,1) \mathrm{s}} |$, scales with the Lundquist number $S$ 
as the theoretical prediction
 $S^{-3/4}$ except for relatively high frequency of the magnetic
 perturbation $\Re \, \omega_{\mathrm{mp}} \tauA$ for high $S$.}
\label{fig:eta-PhiAbs_q2-omgextr}
\end{figure}

Figure~\ref{fig:eta-PhiAbs_q2-omgextr} shows the 
dependence of the magnitude of the $(m,n) = (2,1)$ 
component of the perturbed magnetic flux at the $q=2$ surface,
written as $| \tilde{\varPhi}_{(2,1) \mathrm{s}} |$, 
on the resistivity and the frequency of the magnetic perturbation.
Here, the Fourier components of the magnetic flux is defined by
\begin{equation}
 \tilde{\varPhi}_{(m,n)}
:=
 \frac{\int  \rme^{-\rmi (m\theta - n\zeta)} \tilde{\vB} \cdot \hvn \, \td S}
      {\int \td S}.
\end{equation}
This does not depend on the choice of the flux coordinate\cite{Park-2008}.
Note that this is the total field, instead of the difference from the
vacuum field.

Except for the $S=10^{8}$ cases for relatively high frequency 
$\Re \, \omega_{\mathrm{mp}} \tauA = 3 \times 10^{-3}$,  
$2.5 \times 10^{-3}$ and $2 \times 10^{-3}$, 
the amplitude of the response magnetic flux 
at the rational surface scales as $S^{-3/4}$, 
which is expected from the theory\cite{Fitzpatrick-1998} 
and is shown by the dashed line in Fig.~\ref{fig:eta-PhiAbs_q2-omgextr}.
The scaling is also explained in 
Eqs.~(8) and (9) of Ref.~\onlinecite{Liu-2010}.
The reason for the deviation from the theoretical scaling at relatively
high frequency has not been clarified yet.

\begin{figure}[h]
 \centering 
 \includegraphics[width=0.7\textwidth]{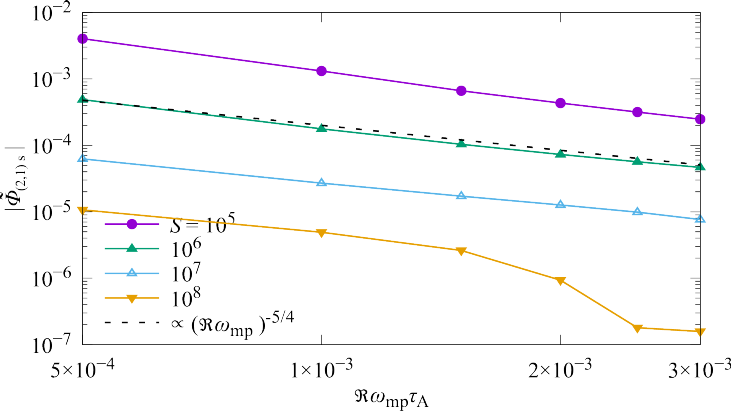}
\caption{The magnitude of the $(m,n)=(2,1)$ component of the
 normalized perturbed magnetic flux at the safety factor $q=2$ surface, 
$| \tilde{\varPhi}_{(2,1) \mathrm{s}} |$, scales with the frequency of the
 magnetic perturbation $\Re \, \omega_{\mathrm{mp}}$ 
as the theoretical prediction
 $( \Re \, \omega_{\mathrm{mp}} )^{-5/4}$ except for relatively high
 frequency for high Lundquist number $S$.}
\label{fig:omgextr-PhiAbs_q2-eta}
\end{figure}

Figure~\ref{fig:omgextr-PhiAbs_q2-eta} shows the scaling of 
$| \tilde{\varPhi}_{(2,1) \mathrm{s}} |$ on 
$\Re \, \omega_{\mathrm{mp}} \tauA$ using the data same as
Fig.~\ref{fig:eta-PhiAbs_q2-omgextr}.
The numerical results agree well with the theoretical 
scaling\cite{Fitzpatrick-1998,Liu-2010}
$( \Re \, \omega_{\mathrm{mp}} )^{-5/4}$
which is shown by the dashed line in Fig.~\ref{fig:omgextr-PhiAbs_q2-eta},
except for relatively high frequency range for $S=10^{8}$.
Here, $\Re \, \omega_{\mathrm{mp}}$ is understood as the slip frequency.
The reason for the deviation from the scaling for high $S$ and 
$\Re \, \omega_{\mathrm{mp}} \tauA$ has not been clarified yet.

\begin{figure}[h]
  \begin{minipage}[t]{0.45\textwidth}
    \centering
    \includegraphics[width=\textwidth]{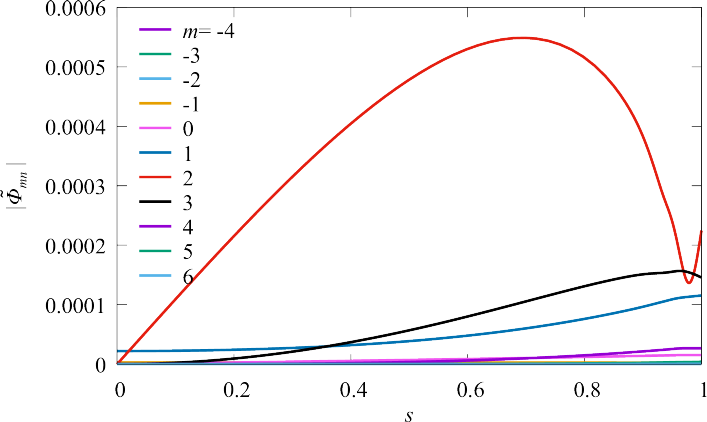}
    \subcaption{Radial profiles of normalized $|\tilde{\varPhi}_{(m,n)}|$ with $n=1$ and 
   $\omega_{\mathrm{mp}}=10^{-3} + 10^{-6} \rmi$.}
    \label{subfig:s-PhiAbs-omgexti-omgextr1m3-H3L2-ns50-dsmn2m4-m}
  \end{minipage}
  \begin{minipage}[t]{0.45\textwidth}
    \centering
    \includegraphics[width=\textwidth]{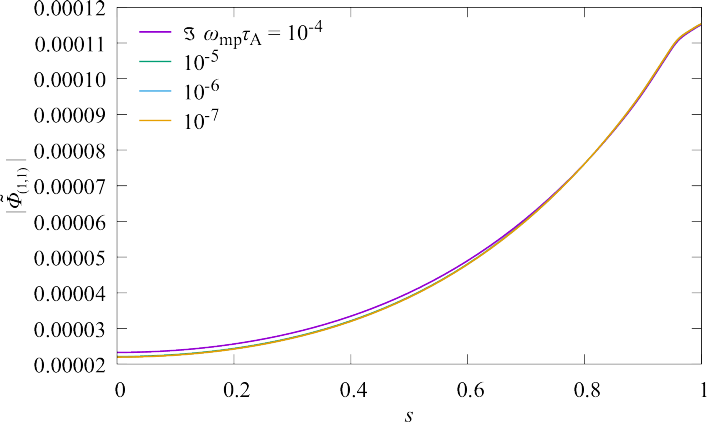}
    \subcaption{$(m, n) = (1, 1)$.}
    \label{subfig:s-PhiAbs-omgexti-omgextr1m3-H3L2-ns50-dsmn2m4-m1}
  \end{minipage}
  \begin{minipage}[t]{0.45\textwidth}
    \centering
    \includegraphics[width=\textwidth]{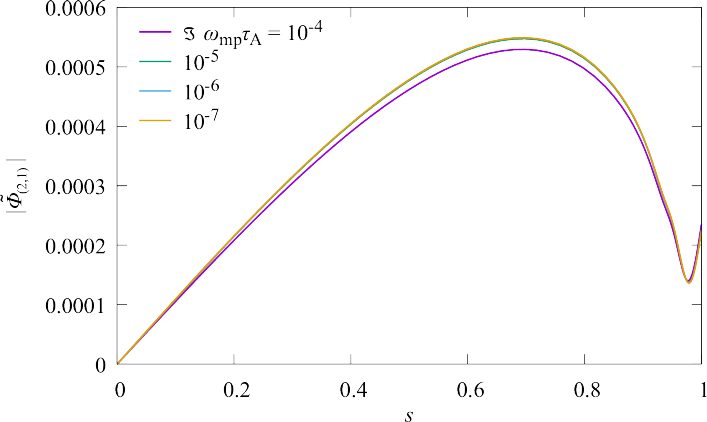}
    \subcaption{$(m, n) = (2, 1)$.}
    \label{subfig:s-PhiAbs-omgexti-omgextr1m3-H3L2-ns50-dsmn2m4-m2}
  \end{minipage}
  \begin{minipage}[t]{0.45\textwidth}
    \centering
    \includegraphics[width=\textwidth]{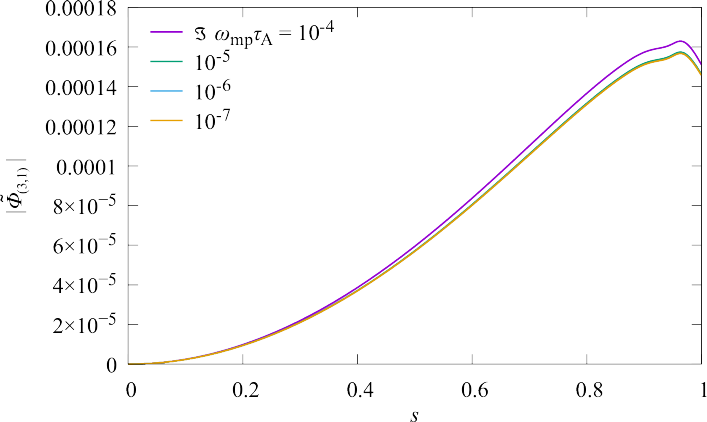}
    \subcaption{$(m, n) = (3, 1)$.}
    \label{subfig:s-PhiAbs-omgexti-omgextr1m3-H3L2-ns50-dsmn2m4-m3}
  \end{minipage}
  \caption{
Radial profiles of (a) normalized 
$|\tilde{\varPhi}_{(m,n)}|$ with $n=1$ and 
   $\omega_{\mathrm{mp}}=10^{-3} + 10^{-6} \rmi$,
and (b), (c), (d) for $(m, n) = (1, 1), (2, 1), (3, 1)$ components,
 respectively, for several $\Im \, \omega_{\mathrm{mp}}$.
 }
  \label{fig:s-PhiAbs-omgexti-omgextr1m3-H3L2-ns50-dsmn2m4}
\end{figure}

Figure~\ref{fig:s-PhiAbs-omgexti-omgextr1m3-H3L2-ns50-dsmn2m4}
shows the radial profiles of 
\subref{subfig:s-PhiAbs-omgexti-omgextr1m3-H3L2-ns50-dsmn2m4-m} 
normalized 
$|\tilde{\varPhi}_{(m,n)}|$ with $n=1$ and 
   $\omega_{\mathrm{mp}} \tauA = 10^{-3} + 10^{-6} \rmi$,
and \subref{subfig:s-PhiAbs-omgexti-omgextr1m3-H3L2-ns50-dsmn2m4-m1},
\subref{subfig:s-PhiAbs-omgexti-omgextr1m3-H3L2-ns50-dsmn2m4-m2},
\subref{subfig:s-PhiAbs-omgexti-omgextr1m3-H3L2-ns50-dsmn2m4-m3}
for 
$(m, n) = (1, 1), (2, 1), (3, 1)$ components,
 respectively, for several $\Im \, \omega_{\mathrm{mp}}$ as an example case.
The real frequency $\Re \, \omega_{\mathrm{mp}} \tauA = 10^{-3}$ was fixed.
We observe that the perturbed magnetic flux sufficiently converged at 
$\Im \,\omega_{\mathrm{mp}} \tauA = 10^{-6}$.
Note that the convergence 
for pure imaginary $\omega_{\mathrm{mp}}$ 
($\Re \, \omega_{\mathrm{mp}} = 0$) 
was not as good as the cases with $\Re \, \omega_{\mathrm{mp}} \neq 0$ 
as seen in Figs.~\ref{fig:s-up1i} and \ref{fig:s-Ab2i}.  
Although the rapid oscillattion in radius does not occur if a positive 
$\Im \, \omega_{\mathrm{mp}}$ is chosen, 
$|\tilde{\varPhi}_{(m,n)}|$ as well as other perturbed quantities such
as $\tilde{u}^{1}_{mn}$ and $\tilde{A}_{2 mn}$ did not converge
so quickly as in 
Fig.~\ref{fig:s-PhiAbs-omgexti-omgextr1m3-H3L2-ns50-dsmn2m4}\subref{subfig:s-PhiAbs-omgexti-omgextr1m3-H3L2-ns50-dsmn2m4-m1}, 
\subref{subfig:s-PhiAbs-omgexti-omgextr1m3-H3L2-ns50-dsmn2m4-m2},
\subref{subfig:s-PhiAbs-omgexti-omgextr1m3-H3L2-ns50-dsmn2m4-m3}.

\section{Conclusions}
\label{sec:conclusion}

We have developed a numerical code
RESTOK (RESponse and STability of TOKamak plasmas) 
 to analyze ideal and resistive MHD linear stability and linear response 
of tokamak plasmas.
%The ideal MHD linear stability analyses for various Solov\'ev equilibria,
%under both fixed and free boundary conditions,
%showed good agreement with the existing well-verified codes.
The present paper focused on a numerical problem that arises in the
response calculations.  
The problem, unreliable oscillatory behavior of the perturbed fields, 
arises when the frequency of the externally applied
magnetic perturbation $\omega_{\mathrm{mp}}$ is set inappropriately in
the response calculations by RESTOK.
For interpreting the problem, 
a toy model for the plasma response problem was constructed, and was analyzed
using the Laplace transform.
By considering the toy model analysis, 
we found a practical resolution for the numerical problem as explained below.
%The frequency of the applied magnetic perturbation 
%$\omega_{\mathrm{mp}}$ must be set so that it does not resonate with any 
%Alfv\'en modes.  For stable plasmas, it is realized by setting 
%$\Im \, \omega_{\mathrm{mp}} > 0$ whereas its amplitude must be taken
%sufficiently small.

A static magnetic perturbation, $\omega_{\mathrm{mp}} = 0$, is often
adopted in experiments, however, it can cause failure in solving the
boundary-value problem for the response analysis even for ordinary
tokamak equilibria because the Alfv\'en continuum extends to $\omega =
0$ normally; the static magnetic perturbation is in resonance with 
the zero-frequency Alfv\'en mode. 
More generally, the matrix inversion for the boundary-value problem fails if 
$\omega_{\mathrm{mp}}$ 
coincides with any frequency in the Alfv\'en spectra.  
In resistive plasmas, the ideal Alfv\'en continuum is broken into many 
discrete eigenmodes at the stable side of the complex $\omega$ plane.
Moreover, the entire half-annulus on the complex
$\omega$ plane with $| \omega |^{2} = | \vk \cdot \vB |^{2} / ( \muo \rho )$ 
with $\Im \, \omega < 0$ is in the 
$\epsilon$-pseudospectrum when the ideal Alfv\'en continuum does not
extend to zero frequency.  When the ideal Alfv\'en continuum extends to
zero frequency,  
it seems natural to guess that the half-annulus 
of the $\epsilon$-pseudospectrum is replaced by a
half-disk at the stable side of the complex plane, although no such
proof has been given so far.
Since the frequencies in the half-annulus (or half-disk) cannot be
distinguished numerically, we have to avoid setting
$\omega_{\mathrm{mp}}$ in the $\epsilon$-pseudospectrum.  
For stable plasmas, a practical resolution for this problem
is therefore to set $\Im \, \omega_{\mathrm{mp}} > 0$, or at the
unstable side, and to take the magnitude of $\Im \,
\omega_{\mathrm{mp}}$ as small as possible.  

Based on this consideration, 
ideal and resistive MHD linear response were performed 
for large-aspect-ratio, circular-cross-section, and zero-beta tokamak
equilibria. 
For the ideal MHD linear response analyses, the resonance 
of the applied magnetic perturbation to the stable kink mode 
was properly captured.  Good agreement was achieved with the results by MINERVA.
For the resistive MHD linear response analyses, the theoretical
dependence of the response field at the resonant surface on the
resistivity and the frequency of magnetic perturbation was successfully
reproduced.

%The resistive MHD linear stability analyses for the Shafranov equilibria
%demonstrated the theoretical dependence of the growth
%rates on the resistivity for the internal kink and tearing modes.
%The growth rates also agreed quantitatively with the results by another 
%reduced MHD code. 

Overall, RESTOK has been developed properly,
however, further extensions should be required for daily uses on 
experimental analyses and designing new machines.
Inclusion of a resistive wall and a feedback loop is necessary.
Extensions to include two-fluid effects in the Ohm's law may be needed
for quantitative evaluation.
Implementation on large parallel computers is indispensable for
calculations including many Fourier mode numbers.
These will be future issues.

\appendix

%\section{Linear response calculation  via Laplace transform using a toy model}
%\label{sec:linearResponseLaplaceTransform}
\section{Additional material of toy model analysis}
\label{sec:toyModelAdditional}

\subsection{Eigenmode Analysis}
\label{subsec:eigenmodeAnalysis}

This section describes eigenmode analysis
for the toy model introduced in Sec.~\ref{sec:toyModelAnalysis}.
The coil current is not considered. 

In the region $0 \leq x \leq a$, a solution to
Eq.~(\ref{eq:BxEq}) takes the form
\begin{equation}
 B_{x}(x, t) = c_{1}(t) \sin k x,
\label{eq:plasmaBxEigenmode}
\end{equation}
where $c_{1}$ expresses the amplitude, 
and $k$ is a wave number that is undetermined yet.
Equation~(\ref{eq:plasmaBxEigenmode}) satisfies the boundary 
condition~(\ref{eq:bdc0}).

In the region $a < x$, a solution 
to Eq.~(\ref{eq:LapBx=0}) takes the form
\begin{equation}
 B_{x}(x, t) = c_{2}(t) \rme^{- \hat{m} x},
\label{eq:vacuumBxEigenmode}
\end{equation}
where $c_{2}$ is the amplitude.  
Equation~(\ref{eq:vacuumBxEigenmode}) satisfies the boundary
condition~(\ref{eq:bdcinf}).

The remaining boundary conditions to satisfy are 
Eqs.~(\ref{eq:bdca1}) and (\ref{eq:bdca2}).
These two equations can be solved to obtain non-zero $c_{1}$ and $c_{2}$
when 
\begin{equation}
 \hat{m} \sin k a + k \cos k a = 0.
\label{eq:kEigenmode}
\end{equation}
This is the eigenmode condition, and determines $k$ for the eigenmodes.
When Eq.~(\ref{eq:kEigenmode}) is satisfied, we obtain
\begin{equation}
 c_{2} 
= 
 \rme^{\hat{m} a} \sin k a \,\, c_{1},
\end{equation}
where $c_{1}$ is undetermined yet.

\begin{figure}[h]
 \centering
 \includegraphics[width=0.7\textwidth]{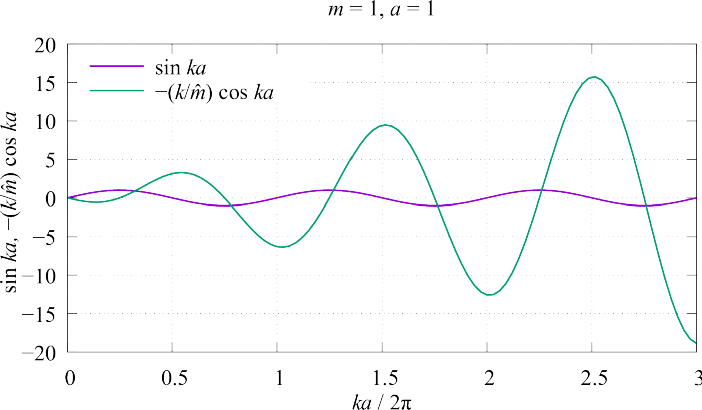}
 \caption{The eigenmode condition (\ref{eq:kEigenmode}) is satisfied 
at the crossings of two curves.  Note that this plot used $m=1$ and $a=1$.}
 \label{fig:eigenmodeCondition}
\end{figure}

Figure~\ref{fig:eigenmodeCondition} shows 
discrete $k$s of the eigenmodes as the crossings of two curves.  
Note that this plot used $m=1$ and $a=1$.
The minimum $k$ satisfying Eq.~(\ref{eq:kEigenmode}) is found 
in the range $\pi / 2 < k a < \pi$.  The next one is found 
in the range $3\pi / 2 < k a < 2\pi$.  In a similar way, we find
discrete $k_{i}$, $i = 1, 2, \ldots$, in the range 
$(i-\frac{1}{2}) \pi < k a < i \pi$ 
corresponding to each eigenmode.

By substituting Eq.~(\ref{eq:plasmaBxEigenmode}) into
Eq.~(\ref{eq:BxEq}), we obtain an evolution equation of $c_{1}$ as
\begin{equation}
 \frac{1}{\vA^{2}}
 \frac{\td^{2} c_{1}}{\td t^{2}}
+ ( k^{2} + \hat{m}^{2} - D ) c_{1}
= 0.
\label{eq:c1EqEigenmode}
\end{equation}
The solution is 
\begin{equation}
 c_{1}
= 
  c_{1+} \rme^{\rmi \omega_{i+} t}
+ c_{1-} \rme^{\rmi \omega_{i-} t},
\label{eq:c1Eigenmode}
\end{equation}
where the eigenfrequency $\omega_{ip}$ with $p = +$ or $-$
is defined in Eq.~(\ref{eq:eigenfrequencyResponse-L}).
Because of the discrete $k_{i}$, the eigenfrequencies are also discrete.
An exponentially growing instability occurs when $D > k_{i}^{2} + \hat{m}^{2}$.

%\subsection{Response analysis}
%\label{subsec:reponseAnalysis}
\subsection{Solution assuming time dependence of response field}
\label{subsec:expiomegamptResponse}

Let us consider the response problem with 
a coil current (\ref{eq:coilCurrent})
at $x=x_{\mathrm{c}}$.
The time dependence of the coil current is assumed 
to be $K(t) = K_{\mathrm{mp}} \rme^{-\rmi \omega_{\mathrm{mp}} t}$.
In this Sec.~\ref{subsec:expiomegamptResponse},
a solution with its time dependence 
$\rme^{-\rmi \omega_{\mathrm{mp}} t}$ will be looked for
as the problem of forced harmonic oscillator typical in classical
mechanics. 
    
Firstly, let us list the general solution in each region:
\begin{equation}
 B_{x}(x, t) 
= 
 \begin{cases}
   c_{1}(t) \sin k x   &  \text{in $0 \leq x < a$},
%\label{eq:plasmaBxResponse}
\\
   c_{2+}(t) \rme^{\hat{m} x} + c_{2-}(t) \rme^{- \hat{m} x}  &  \text{in $a < x < x_{\mathrm{c}}$,}  
%\label{eq:vacuum2BxResponse}
\\
   c_{3}(t) \rme^{- \hat{m} x}  &  \text{in $x_{\mathrm{c}} < x$},
%\label{eq:vacuum3BxResponse}
 \end{cases} 
\label{eq:BxResponse}
\end{equation}
respectively, 
where $c_{1}$, $c_{2\pm}$, and $c_{3}$ are amplitudes.
The wavenumber $k$ is undetermined yet.
The boundary conditions~(\ref{eq:bdc0}) and (\ref{eq:bdcinf})
are satisfied.

Using the boundary conditions 
(\ref{eq:bdca1}), (\ref{eq:bdca2}), (\ref{eq:bdcxc1}) 
and (\ref{eq:bdcxc2}),
the amplitude $c_{1}$ is obtained as
\begin{equation}
 c_{1}(t)
=
 \frac{\rmi K(t) \rme^{-\hat{m} (x_{\mathrm{c}} - a)}}
      { \sin k a + \frac{k}{\hat{m}} \cos k a },
\label{eq:c1Response}
\end{equation}
and the amplitudes $c_{2+}$, $c_{2-}$ and $c_{3}$ are expressed 
in terms of $c_{1}$ similar to 
Eqs.~(\ref{eq:c2+Response-L}), (\ref{eq:c2-Response-L}), and 
(\ref{eq:c3Response-L}), respectively.

By assuming that $c_{1}(t)$ has the same time dependence as the coil
current $K(t)$ as 
$c_{1}(t) = c_{\mathrm{mp}} \rme^{-\rmi \omega_{\mathrm{mp}} t}$, 
Then the governing equation in the plasma region (\ref{eq:BxEq})
yields 
\begin{equation}
 \left(
  -\frac{\omega_{\mathrm{mp}}^{2}}{\vA^{2}}
  + k^{2} + \hat{m}^{2} - D
 \right)
 c_{\mathrm{mp}}
 = 0.
\label{eq:kEqResponse}
\end{equation}
Since $c_{\mathrm{mp}} \neq 0$, 
we obtain
\begin{equation}
 k 
=
 k_{\mathrm{mp}}
=:
 \sqrt{ \frac{\omega_{\mathrm{mp}}^{2}}{\vA^{2}} - \hat{m}^{2} + D }
\label{eq:kResponse}
\end{equation}
for the given $\omega_{\mathrm{mp}}$.
The coefficient $c_{\mathrm{mp}}$ is determined
by substituting $k_{\mathrm{mp}}$ into 
Eq.~(\ref{eq:c1Response}) divided by $\rme^{-\rmi \omega_{\mathrm{mp}} t}$.

Summarizing, the solution in the plasma region is
\begin{equation}
 B_{x}(x, t)
=
 \frac{\rmi K_{\mathrm{mp}} \rme^{-\hat{m}(x_{\mathrm{c}}-a)} }
      { \sin k_{\mathrm{mp}} a + \frac{k_{\mathrm{mp}}}{\hat{m}} \cos k_{\mathrm{mp}} a }
 \rme^{-\rmi \omega_{\mathrm{mp}} t} \sin k_{\mathrm{mp}} x.
\label{eq:plasmaBxResponseSolution}
\end{equation}
This is the same as the first term
of Eq.~(\ref{eq:Bx-L-noResonance}) obtained via Laplace transform.  

If $\omega_{\mathrm{mp}}$ is given so that 
$k_{\mathrm{mp}}$ matches $k_{i}$ satisfying the eigenmode condition
(\ref{eq:kEigenmode}), the denominator of 
Eq.~(\ref{eq:plasmaBxResponseSolution}) becomes zero 
and the response field diverges.

For a reference, the solution without a plasma, i.e. 
the coil current exists at $x_{\mathrm{c}}$ in the entire vacuum region,
can be obtained by a similar calculation.  It is given as
\begin{equation}
 B_{x}(x, t)
=
 \frac{\rmi K_{\mathrm{mp}}}{2} 
 \rme^{- \hat{m} x_{\mathrm{c}}}
 ( \rme^{\hat{m} x} - \rme^{- \hat{m} x} )
 \rme^{-\rmi \omega_{\mathrm{mp}} t}
\label{eq:BxVacuum}
\end{equation}
in the region $0 \leq x < x_{\mathrm{c}}$.

\section{Linear stability calculations}
\label{sec:linearStability}

\subsection{Ideal linear stability}
\label{subsec:idealLinearStability}

Section~\ref{subsec:idealLinearStability} presents benchmark results of 
ideal linear MHD stability analyses.
Tables~\ref{tb:idealLinearStability-1} and \ref{tb:idealLinearStability-2}
show comparison of ideal MHD linear stability calculations of
 Solov\'ev equilibria, originally presented in 
Ref.~\onlinecite{Kerner-1998-CASTOR}.  
In Table~\ref{tb:idealLinearStability-1}, the first 13 columns are
copied from TABLE~1 of Ref.~\onlinecite{Kerner-1998-CASTOR},
while in Table~\ref{tb:idealLinearStability-2}, the first 7 columns are 
copied from TABLE~2 of Ref.~\onlinecite{Kerner-1998-CASTOR}.
The results by RESTOK agree well with those by the other existing codes.

\begin{table}[h]
\caption{Comparison of ideal MHD linear stability calculations of
 Solov\'ev equilibria.  Square
 of the normalized growth rates $\gamma^{2}$
 by various codes including RESTOK are
 summarized.  
First 13 columns are copied from TABLE~1 of
 Ref.~\onlinecite{Kerner-1998-CASTOR}. }
\label{tb:idealLinearStability-1}
 \begin{tabular}[t]{cccccccccccccc}
\hline
$\veps$  & $E$  &  $\varLambda$  &  $q(0)$ &  $q(1)$  &  $n$  &  CASTOR  &
    KERNER  & PEST-1  & ERATO &  Degtyarev & NOVA  &  Spector  & RESTOK \\
\hline\hline
1/6 & 1 & 2 & 1.791 & 2.0 & 1 & 0.216 & 0.202 & 0.204 & $-$ &  0.211 &
    0.208 & $-$ & 0.2043 \\
1/6 & 1 & 2 & 2.239 & 2.5 & 1 & 0.513 & 0.504 & 0.506 & $-$ &  0.511 &
    0.508 & $-$ & 0.5060 \\
1/3 & 2 & 1 & 0.3 & 0.522 & 2 & 0.429 & 0.413 & 0.427 & 0.431 & 0.430 &
    0.430 & 0.432 & 0.4314 \\
1/3 & 2 & 1 & 0.7 & 1.219 & 2 & 0.12 & 0.118 & 0.119 & 0.120 & 0.121 &
    0.119 & 0.118 & 0.1202  \\
1/3 & 2 & $\infty$ &  1.2 & 2.090 & 1 & 0.74 & $-$ & 0.75 & 0.78 & $-$ &
    0.748 & $-$ & 0.7504 \\
1/3 & 2 & $\infty$ & 2.0 & 3.483 & 1 & 0.66 & $-$ & 0.68 & 0.75 & $-$ &
    0.656 & $-$ & 0.6687 \\
1/3 & 2 & $\infty$ & 0.6 & 1.045 & 2 & 1.338 & $-$ & 1.31 & 1.40 & 1.32
  & 1.35 & $-$ & 1.3688 \\ 
1/3 & 2 & $\infty$ & 1.0 & 1.741 & 2 & 1.03 & $-$ & 1.03 & 1.07 & 1.06 &
    1.03 & $-$ & 1.0572 \\
\hline
 \end{tabular}
\end{table}

\begin{table}[h]
\caption{Comparison of ideal linear MHD stability calculations of
 Solov\'ev equilibria.  The normalized eigenvalues $\lambda$ 
by various codes are summarized.  
First 7 columns are copied from TABLE~2 of
 Ref.~\onlinecite{Kerner-1998-CASTOR}. }
\label{tb:idealLinearStability-2}
 \begin{tabular}[t]{cccccccc}
\hline
 $n$ & $q(0)$ & $E$ & CASTOR & ERATO & MARS & TERPSICHORE & RESTOK \\
\hline\hline
2 & 0.3 & 2 & 1.255 & 1.26 & 1.26 & 1.25 &  1.2557 \\
2 & 0.7 & 2 & 0.284 & 0.284 & 0.284 & 0.284 & 0.2841 \\
3 & 0.75 & 1 & 0.05384 & 0.0541 & 0.0533 & 0.0538 & 0.05396 \\
\hline
 \end{tabular}
\end{table}

\subsection{Resistive linear stability}
\label{subsec:resistiveLinearStability}

This section presents calculation results of growth rates of resistive MHD
instabilities.  In order to show resistivity dependence of the
growth rate clearly, we chose large-aspect-ratio and 
circular-cross-section tokamak equilibria with the aspect ratio $A=20$.
The plasma beta was almost zero, 
and the toroidal current density profile were assumed to be 
$\langle j_{\mathrm{t}} / R \rangle 
= j_{0} ( \psi - \psi_{0} ) / (  \psi_{a} - \psi_{0} ) $,
where angle brackets denote flux surface average, 
$R$ is the major radius,
$\psi$ is the poloidal flux function, 
and subscripts $0$ and $a$ denote values at the magnetic axis and the
plasma edge, respectively.  
The toroidal current density at the magnetic axis is denoted by $j_{0}$, which
controls the safety factor.
Deuterium plasmas were considered.
The equilibria were calculated by MEUDAS.\cite{Azumi-MEUDAS}

Two values of $j_{0}$ were used in this study.
One gives the safety factor at the plasma edge $q_{a} = 1.9$, while the
other gives $q_{a} = 3.9$.
The internal kink mode is unstable for the 
 $q_{a} = 1.9$ equilibrium, while the tearing mode is unstable for the 
$q_{a} = 3.9$ equilibrium.
The dominant Fourier harmonics is $(m,n) = (1,1)$ for the internal kink
mode, while $(m,n) = (2,1)$ for the tearing mode.

\begin{figure}[h]
 \centering 
 \includegraphics[width=0.7\textwidth]{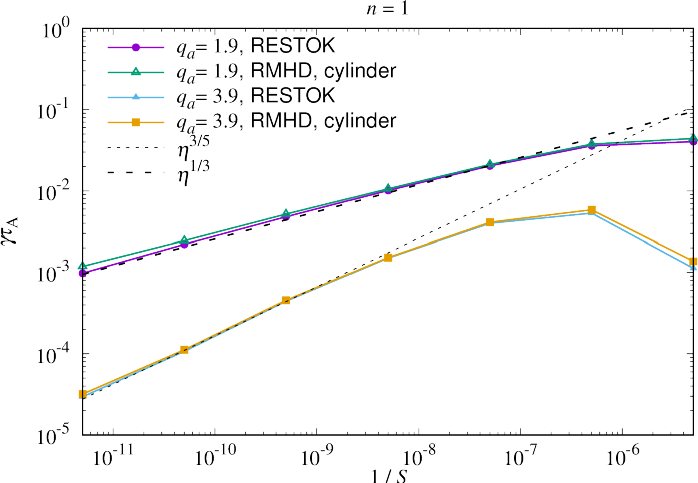}
\caption{Resistivity dependence of internal kink and tearing modes'
 growth rates $\gamma \tauA$ for the aspect ratio $A=20$ and 
circular-cross-section tokamak equilibria with almost zero beta.  
The horizontal axis is the inverse of the Lundquist number $1/S$.
The growth rates of the internal kink modes for the 
edge safety factor $q_{a} = 1.9$
and the tearing modes for $q_{a} = 3.9$ agree well with
the growth rates obtained by another code that solves 
the linearized equations of the low-beta reduced MHD in cylindrical geometry.
The growth rates also agree well with the theoretical dependence.
The deviations at small $S$ is because of the finite plasma size.
}
\label{fig:eta-gam}
\end{figure}

Figure~\ref{fig:eta-gam} shows the resistivity dependence of growth
rates of internal kink and tearing modes.
The resistivity was assumed to be constant in the plasma.
The horizontal axis is the inverse of the Lundquist number
 $1/S$, and the vertical axis is the growth rate $\gamma$ normalized by
 the Alfv\'en time $\tauA$ defined by $R_{\mathrm{ax}} / V_{\mathrm{A}}$
  with 
$R_{\mathrm{ax}}$ and $V_{\mathrm A}$ being 
the major radius of the magnetic axis and the Alfv\'en velocity on the
magnetic axis, respectively.  
In the figure, ``RESTOK'' denotes the results 
 obtained by the RESTOK code, while ``RMHD, cylinder'' denotes 
the results obtained by another numerical code that solves the
linearized equations of the low-beta
reduced MHD\cite{Strauss-1976} in cylindrical geometry. 
The data by the two codes agree very well, as
 well as the theoretical dependence on the resistivity\cite{F-K-R-1963}.
The deviations at small $S$ is because of the finite plasma size.

\begin{acknowledgments}
MF was supported by QST Research Collaboration for Fusion DEMO and QST Research Collaboration for Theory and Simulation.
\end{acknowledgments}

\section*{Conflict of Interest}

The authors have no conflicts to disclose.

\section*{Author Contributions}

Masaru Furukawa:
Conceptualization (equal),
Data Curation (lead)
Formal Analysis (lead),
Funding Acquisition (lead),
Investigation (equal),
Methodology (equal),
Project Administration (equal),
Resources (lead),
Software (lead),
Supervision (equal),
Validation (equal),
Visualization (equal),
Writing/Original Draft Preparation (lead),
Writing/Review \& Editing (equal)

Nobuyuki Aiba:
Conceptualization (equal),
Data Curation (supporting),
Formal Analysis (supporting),
Funding Acquisition (supporting),
Investigation (equal),
Methodology (equal),
Project Administration (equal),
Resources (supporting),
Software (supporting),
Supervision (equal),
Validation (equal),
Visualization (equal),
Writing/Original Draft Preparation (supporting),
Writing/Review \& Editing (equal)

\section*{Data Availability Statement}

The data that support the findings of this study are available from the
corresponding author upon reasonable request.

%aipnum4-2.bst 2019-01-14 (MD) hand-edited version of apsrev4-1.bst

\end{document}